%% file: example_paper.tex
\documentclass{article}

\usepackage{microtype}
\usepackage{graphicx}
\usepackage{subcaption}
\usepackage{booktabs} 
\usepackage{tabularx}
\usepackage{booktabs,tabularx,longtable,array}
\usepackage[table]{xcolor}
\definecolor{lightblue}{RGB}{225,240,252}
\definecolor{greyblue}{RGB}{238,243,248}
\definecolor{greyred}{RGB}{247,241,241}
\definecolor{lightyellow}{RGB}{255,250,225}
\usepackage{threeparttable}

\usepackage{hyperref}

\usepackage[preprint]{icml2027}

\usepackage{amsmath}
\usepackage{amssymb}
\usepackage{mathtools}
\usepackage{amsthm}

\usepackage[capitalize,noabbrev]{cleveref}

\theoremstyle{plain}

\theoremstyle{definition}

\theoremstyle{remark}

\usepackage[textsize=tiny]{todonotes}

\begin{document}

\twocolumn[
  \icmltitle{EvoServe: Evolving LLM Inference Serving Systems through Recursive Self-Improvement}



  \icmlsetsymbol{equal}{*}

  \begin{icmlauthorlist}
    \icmlauthor{Daili Hua}{equal,yyy}
    \icmlauthor{Guoqing Jiang}{equal,comp}
    \icmlauthor{Liwei Chen}{comp}
    \icmlauthor{Zhiheng Qin}{comp}
    \icmlauthor{Xuanping Li}{comp}
    \icmlauthor{Wentao Zhang}{yyy}
  \end{icmlauthorlist}

  \icmlaffiliation{yyy}{Peking University}
  \icmlaffiliation{comp}{Kuaishou Technology}

  \icmlcorrespondingauthor{Wentao Zhang}{wentao.zhang@pku.edu.cn}

  \icmlkeywords{Machine Learning, ICML}

  \vskip 0.3in
]



\printAffiliationsAndNotice{\icmlEqualContribution}

\begin{abstract}
LLM inference services must sustain high throughput on a fixed compute budget while meeting latency requirements. Throughput gains may come at the cost of higher latency or lower generation quality, and deployed changes can shift performance bottlenecks. Given these dependencies, effective optimization requires continually reassessing bottlenecks and adapting the search strategy based on prior experience. We introduce EvoServe, a human-guided recursive self-improvement (RSI) framework for LLM inference serving. Starting from the approved configuration, a coding agent uses profiling results and prior experience to implement and evaluate candidate changes, checking generation quality when needed. Approved changes update the baseline for subsequent rounds, while a persistent skill retains experimental evidence and decision rationales to guide future exploration. The researcher sets stage goals, guides the search when necessary, and reviews deployment proposals. Across two SGLang deployments, throughput rose from 1.14 to 2.14 QPS on RTX PRO 5000 and from 28.81 to 34.34 QPS on H20, where mean TTFT also fell by 22.6\% at the lower load. Our analysis shows how configuration changes can reverse optimization gains and how prior failures guide candidate design.
\end{abstract}

\section{Introduction}

\begin{figure}[t]
    \centering
    \includegraphics[width=\linewidth]{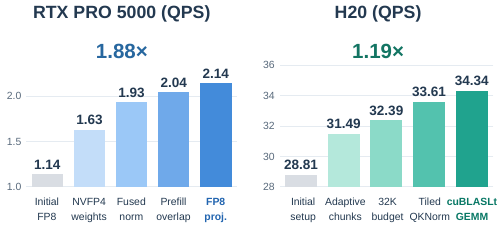}
\caption{Throughput reached 1.88× baseline on RTX PRO 5000 and 1.19× baseline on H20. RTX tests used an offered load of 1.5 requests/s initially and 3 thereafter, while H20 tests used 44 requests/s throughout.}
\label{fig:figure0}
\end{figure}

LLM inference services must sustain high throughput on a fixed GPU budget while keeping time to first token (TTFT) and time per output token (TPOT) low. These objectives can conflict when prefill and decoding share a GPU. Batching improves device utilization, but prefilling a long prompt can delay decoding for requests in flight \citep{zhong2024distserve,agrawal2024taming}. Prior work addresses these trade-offs through several techniques. Chunked prefill interleaves prompt processing with decoding, prefix caching reuses computation across requests, quantization lowers precision to reduce computation and memory traffic, and speculative decoding advances several tokens per target-model verification \citep{agrawal2024taming,zheng2024sglang,lin2025qserve,leviathan2023fast}. When combined, their end-to-end benefits depend on the workload and the current configuration. A faster operator can expose previously hidden cross-device communication on the critical path. As changes accumulate, bottlenecks shift, requiring repeated profiling and end-to-end evaluation \citep{zhu2025nanoflow}.

\begin{figure*}[t]
  \centering
  \includegraphics[width=0.99\linewidth]{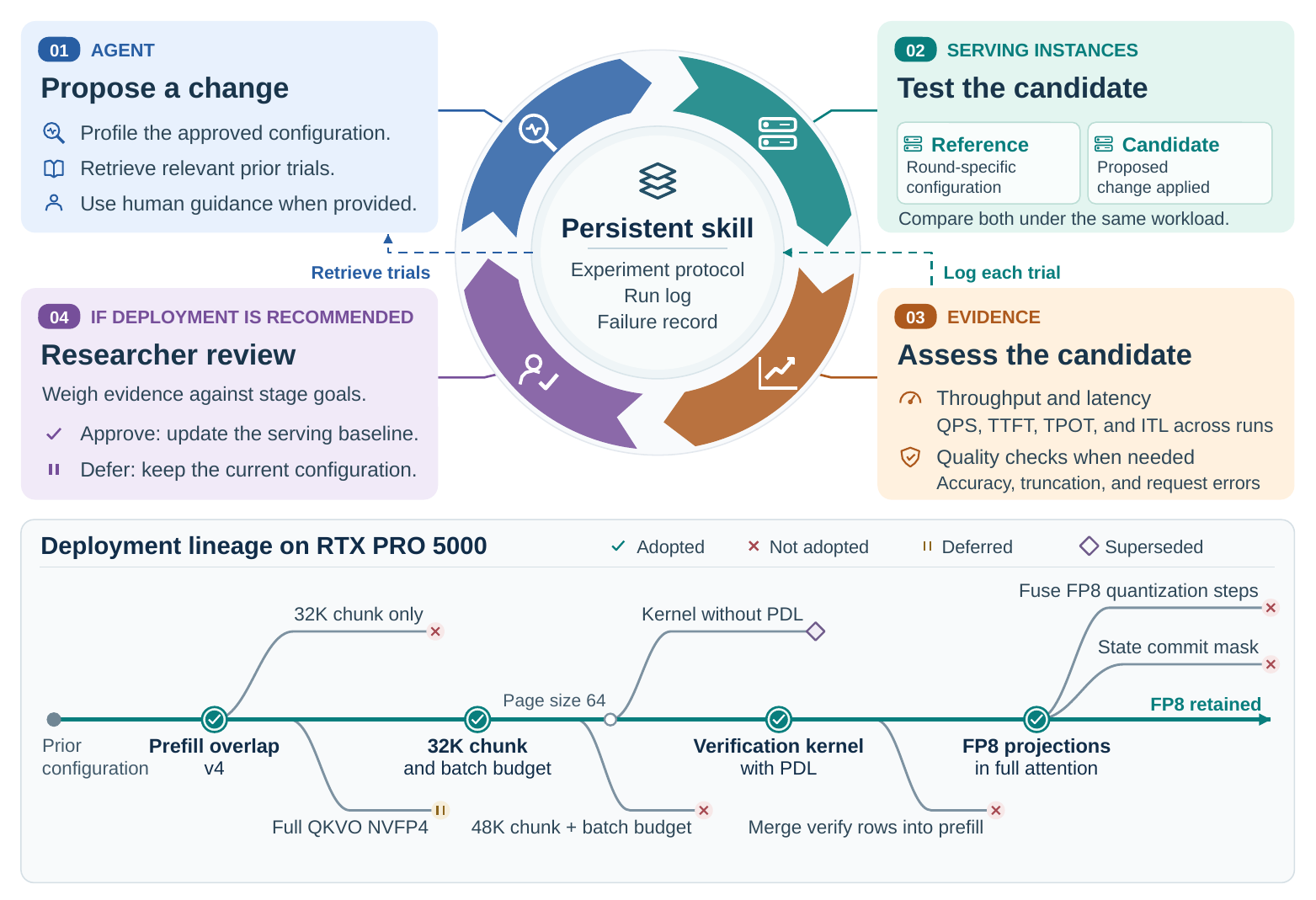}
\caption{EvoServe’s recursive self-improvement loop. The agent uses profiling results and prior evidence to propose, implement, and evaluate candidates. The researcher sets stage goals, guides the search when needed, and reviews deployment proposals. Approved changes update the baseline, while a persistent skill retains experimental evidence and decision rationales across sessions. The example tree shows four successive deployment decisions on RTX PRO 5000 and the alternatives considered at each stage.}
  \label{fig:figure1}
\end{figure*}

Coding agents can automate much of this cycle by analyzing execution traces, modifying engine code, and running benchmarks. Prior work explores how agents reuse experience and inherit engine code and experimental reports across sessions \citep{xu2026seis,zhao2024expel}. In production, agents also use profiling to guide optimization and submit changes for review \citep{wang2026herschel,lin2026eco}. Related benchmarks evaluate agents on inference serving and repository-level optimization tasks \citep{yeon2026inferencebench,nangia2026iso}. For recursive self-improvement of an inference service, we focus on how deployment decisions shape subsequent rounds. Approved changes establish the next baseline, while the reasons for deferring candidates guide future exploration.

These observations raise two questions. First, how should throughput, latency, and quality inform deployment decisions? A throughput gain may come at the cost of higher latency, or a targeted evaluation may reveal a quality regression. Such trade-offs depend on stage goals and constraints. Second, how should earlier trials guide subsequent exploration as the configuration evolves? A backend change may warrant retesting a previously unsuccessful candidate, while an earlier quality regression may indicate which state-update semantics to preserve. In both cases, deciding how to proceed requires information about earlier trials that the final configuration alone cannot provide.

We therefore introduce EvoServe, a human-guided recursive self-improvement (RSI) framework for LLM inference serving. Each optimization round shapes subsequent exploration through two complementary mechanisms. Approved changes update the serving configuration, potentially shifting performance bottlenecks, while accumulated evidence informs the agent’s subsequent hypotheses and implementation choices. As the service evolves, the agent can thus refine both the service itself and its optimization strategy. Human guidance keeps this process aligned with deployment objectives and quality constraints. We evaluate EvoServe on two SGLang deployments using RTX PRO 5000 and H20.

Our contributions are as follows.
\begin{itemize}
    \item \textbf{Human-guided recursive self-improvement.}
    We introduce EvoServe, where a coding agent implements and evaluates candidate changes through controlled experiments. The researcher sets stage goals, provides guidance when needed, and reviews proposals.

    \item \textbf{Cross-round reuse of experimental evidence.}
    We design a persistent skill that links measurements to configurations and records decision rationales, helping later sessions identify candidates for retesting and refine new implementations.

    \item \textbf{An empirical study of two deployments.}
    EvoServe went from 1.14 to 2.14 QPS per instance on RTX PRO 5000 and from 28.81 to 34.34 QPS at saturation on H20, as shown in Figure~\ref{fig:figure0}. We analyze how performance and quality shaped deployment decisions.
\end{itemize}

\section{Related Works}
\subsection{Accelerating LLM inference.}

The throughput and latency of LLM serving depend on token generation, cross-device communication, and how requests share memory and compute. Quantization methods range from INT8 inference in SmoothQuant to mixed precision in QServe and format-specific FP4 quantization in MR-GPTQ \citep{xiao2023smoothquant,lin2025qserve,egiazarian2026bridging}. Attention kernels such as FlashAttention reduce memory traffic through tiling, while FlashAttention-4 overlaps computation and memory operations on Blackwell GPUs. FlashInfer supports diverse request shapes and cache layouts \citep{dao2022flashattention,zadouri2026flashattention,ye2025flashinfer}. Speculative decoding accelerates generation by verifying multiple draft tokens in one target-model pass \citep{leviathan2023fast}. EAGLE-3 uses features from multiple target-model layers for drafting, while DFlash generates drafts in parallel through block diffusion \citep{li2026eagle,chen2026dflash}. To reduce communication overhead in distributed MoE inference, COMET overlaps communication with expert computation, while Sem-MoE coordinates expert placement and token scheduling \citep{zhang2025comet,li2026semantic}. At the serving level, Orca schedules requests per iteration, vLLM pages the KV cache, and SGLang reuses cached prefixes \citep{yu2022orca,kwon2023efficient,zheng2024sglang}. Managing prefill–decode interference involves both scheduling and resource allocation. Sarathi-Serve interleaves prefill chunks with decoding, while QoServe adapts chunk sizes to latency targets \citep{agrawal2024taming,goel2026qoserve}. DistServe assigns the two phases to separate GPUs, while TaiChi combines colocated and disaggregated execution to meet TTFT and TPOT targets \citep{zhong2024distserve,wang2025prefill}. When combined, the end-to-end benefits of these techniques depend on the workload and current configuration.

\subsection{Recursive Self-Improvement in LLM Inference Serving}


Recursive self-improvement (RSI) enables systems to improve their own capacity for further improvement \citep{zhang2026darwin,zhang2026hyperagents}. Recent applications span code generation \citep{zelikman2023self}, automated research \citep{srikanth2026recursive}, and robotics \citep{wang2026stops}. In LLM inference serving, shifting bottlenecks require agents to adapt their optimization strategies through two recurring decisions. The first is whether to deploy a candidate. ECO uses production data to identify opportunities and submits generated changes for review \citep{lin2026eco}, while Herschel uses execution traces to guide code changes reviewed by experts \citep{wang2026herschel}. The second is how prior results inform candidate selection and implementation. FunSearch and AlphaEvolve use execution feedback to refine candidate programs \citep{romera2024mathematical,novikov2025alphaevolve}, while Reflexion and ExpeL leverage prior attempts to guide decisions \citep{shinn2023reflexion,zhao2024expel}. InferenceForge improves aggregate throughput under per-user generation-speed constraints \citep{inferenceforge}. SEIS examines how correct and mistaken conclusions shape subsequent search across sessions \citep{xu2026seis}.

Related benchmarks evaluate repository-level performance optimization \citep{nangia2026iso}, open-ended server construction \citep{yeon2026inferencebench}, and hours-long inference-engine optimization \citep{rsiinferencebench}. They assess agents within individual task episodes using metrics such as end-to-end speedup \citep{rsiinferencebench}, quality-constrained speedup \citep{wu2026rsibench}, and the value of latency-qualified tokens per GPU dollar \citep{zhong2026serverbench}. These studies motivate the question of what later rounds should inherit from deployment review. EvoServe supports recursive self-improvement by retaining both the approved configuration and the evidence behind deployment decisions, enabling the agent to revisit deferred candidates and refine new proposals across sessions, with human guidance when needed.

\section{EvoServe}
\label{sec:evoserve}

EvoServe organizes inference-serving optimization into stages, each of which may span several experimental rounds. In each round, the agent builds a candidate from the currently approved configuration and evaluates it against a round-specific reference. When the agent recommends deployment, the researcher weighs the measured gains against the stage’s latency and quality constraints. The evidence behind these decisions remains available to guide later experiments. Algorithm~\ref{alg:algorithm1} summarizes the overall loop.

\subsection{System Architecture and Cross-Round State}
\label{sec:evoserve-architecture}

\textbf{System architecture and configuration inheritance.} Each round \(t\) starts from the current serving baseline \(B_t\). The agent constructs a candidate by applying the proposed change to \(B_t\), retaining the optimizations adopted in earlier rounds. Depending on resource availability, the agent can test the candidate on a secondary instance while the primary instance continues serving, or evaluate the reference and candidate sequentially on the same hardware. If the change is adopted, the agent updates the saved baseline to \(B_{t+1}\). Otherwise, \(B_{t+1}=B_t\), and subsequent trials inherit the same configuration.

\textbf{Experiment records and cross-round reuse.} EvoServe maintains a persistent skill \(S\) and a separately archived session log. The skill specifies the experimental protocol and stores the cumulative configuration changes approved for deployment, a run log, and a record of unsuccessful trials. The run log links each run’s label and recorded settings to its measurements. For selected candidates, the failure record documents the test conditions, observed problems, and reasons for deferring or rejecting the change. The session log preserves the full recorded interaction, including the agent’s analyses, actions, and reports, along with any search guidance or deployment decisions communicated by the researcher. 

When a related bottleneck arises in round \(t\), the agent can draw on these records to decide what earlier findings still apply. We denote the records retrieved in that round by \(H_t\). The agent can consult the run log to recover earlier measurements and identify their reference configurations, and the failure record to assess whether a previously observed limitation still applies under \(B_t\). Earlier findings can also guide the design of a new candidate. For example, the agent revisited MoE output fusion after changes to prefill and cross-GPU communication, even though the run log showed no throughput gain on the earlier configuration.

\subsection{Per-Round Optimization and Candidate Evaluation}
\label{sec:evoserve-evaluation}
\textbf{Bottleneck hypotheses and controlled comparisons.} Each round examines throughput and latency bottlenecks in the approved configuration \(B_t\) under the target workload. Stage goals, profiling results, and prior trial records \(H_t\) guide the agent’s choice of hypothesis and proposed change \(\Delta_t\), with researcher input in some rounds. To test \(\Delta_t\), the agent constructs a candidate configuration \(C_t\) and selects a round-specific reference \(R_t\). The agent uses \(B_t\) as \(R_t\) unless additional settings must be held fixed to isolate the effect of \(\Delta_t\). For an independently switchable change, the agent holds the workload and engine version fixed and varies only the execution path under test. For example, to test whether cross-GPU reductions limit prefill throughput, the agent splits a batch in two and overlaps computation on one half with AllReduce on the other. It compares \(C_t\) and \(R_t\) with overlap enabled and disabled, respectively, using throughput, communication overlap, and the main compute stream’s busy fraction to assess whether additional idle time offsets the benefits of overlap. Changes tested together are evaluated as a group.



\begin{algorithm}[t]
\caption{EvoServe's optimization loop}
\label{alg:algorithm1}
\renewcommand{\algorithmicrequire}{\textbf{Input:}}
\renewcommand{\algorithmicensure}{\textbf{Output:}}
\begin{algorithmic}[1]
\REQUIRE Workload $W$, persistent skill $S$
\ENSURE Updated skill $S$ and serving baseline

\FOR{each optimization round $t$}
    \STATE $B_t \gets S.\mathrm{baseline}$
    \STATE $P_t \gets$ available profiling evidence for $B_t$ under $W$
    \STATE $H_t \gets \mathrm{RetrieveTrials}(S, P_t)$
    \STATE Propose $\Delta_t$ using $P_t$, $H_t$, stage goals, and any researcher input
    \STATE $(R_t, C_t) \gets \mathrm{BuildComparison}(B_t, \Delta_t)$
    \STATE Evaluate $C_t$ against $R_t$ on $W$ under the current protocol and store the results in $M_t$
    \STATE Run any required quality checks and add their results to $M_t$
    \STATE Assess $\Delta_t$ using $M_t$, prior findings, and stage goals
    \IF{the change is submitted for review}
        \STATE Present $M_t$ and relevant prior findings to the researcher
    \ENDIF
    \IF{the change is adopted for deployment}
        \STATE $S.\mathrm{baseline} \gets \mathrm{Apply}(B_t, \Delta_t)$
    \ENDIF
    \STATE Record the outcome, decision rationale, and relevant findings in $S$
\ENDFOR
\STATE \textbf{return} $S$ and $S.\mathrm{baseline}$
\end{algorithmic}
\end{algorithm}

\textbf{Performance screening and repeated measurements.}
The harness records throughput in completed requests per second (QPS), time to first token (TTFT), and time per output token (TPOT). Depending on the deployment, it also tracks inter-token latency (ITL) or mean speculative acceptance length. During speculative decoding, the target model verifies draft tokens proposed by the multi-token prediction (MTP) module. We measure acceptance length as the number of output tokens per verification round, including accepted draft tokens and one additional target-model token.




When automatic screening is used, the harness compares the candidate \(C_t\) with the saved baseline \(B_t\). It rejects the candidate if any monitored metric meets a rejection condition. Otherwise, it accepts the candidate if the relative increase in throughput or the relative decrease in mean TTFT meets the deployment’s acceptance threshold. All other candidates receive a neutral verdict. Appendix~\ref{workloads and evaluation protocols} lists the thresholds and rejection conditions for each deployment.

A neutral verdict leaves \(B_t\) unchanged unless the researcher later approves the candidate for deployment. For repeated throughput comparisons, the agent tests \(C_t\) and its round-specific reference \(R_t\) under the same workload and reports the percentage change in median throughput relative to \(R_t\).

\textbf{Quality screening and execution-path coverage.}
The agent checks the generation quality of \(C_t\) when a proposed change may affect model outputs, such as by altering quantization precision or state updates. It scores responses against reference answers and checks for output truncation and request errors. When standard prompts do not reliably exercise the execution path under test, the agent adapts the workload for a targeted evaluation. For example, the agent added long prefixes to trigger quantized AllReduce during prefill and compared answer accuracy under dynamic and static scaling.

\subsection{Human Guidance and Deployment Decisions}
\label{sec:evoserve-human-guidance}

\begin{figure*}[t]
  \centering
  \includegraphics[width=\linewidth]{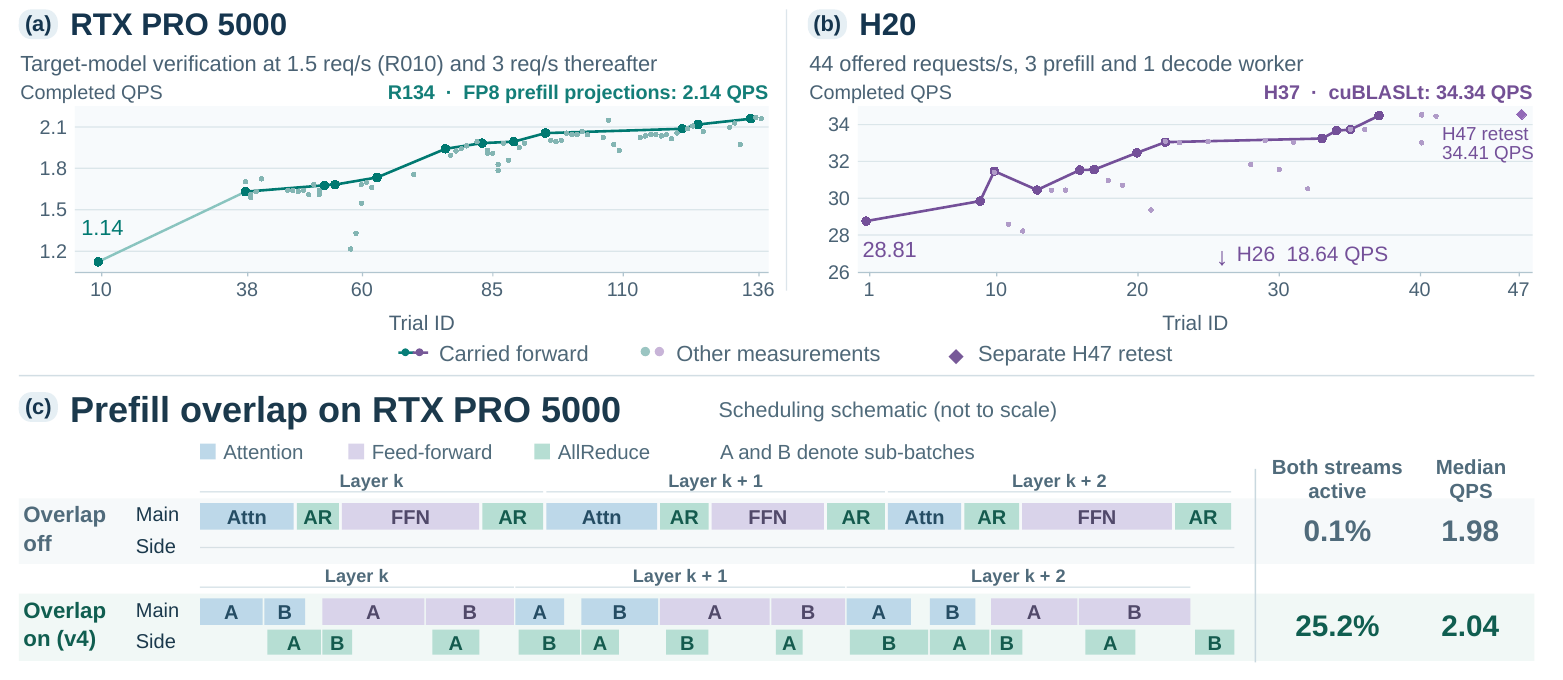}
\caption{Throughput trajectories and repeated serving comparisons. (a) Single-instance throughput on RTX PRO 5000 under target-model verification at 3 offered requests/s. (b) Saturation throughput on H20 at 44 offered requests/s. Stars in (a) and (b) indicate changes adopted at each stage. Lines connect configurations carried forward across rounds and their confirmation runs. Lighter points show other measurements. (c) Prefill on CUTLASS with and without two-batch overlap (TBO). Our fourth implementation (v4) overlaps computation on one sub-batch with AllReduce on the other and reuses each sub-batch’s attention plan across layers.}
\label{fig:figure2}
\end{figure*}

\begin{table*}[t]
\centering
\caption{Selected single-instance trials on RTX PRO 5000 under target-model verification. The offered load was 1.5 requests/s for R010 and 3 requests/s for all other trials shown. Arrows show changes from reference to candidate. We report individual measurements for single runs and medians for repeated runs. GSM8K scores give candidate accuracy on 300 problems. Trial IDs correspond to Table~\ref{tab:rtx-all-serving}.}
\label{tab:5000pros}
\begingroup
\fontsize{8.8pt}{9pt}\selectfont
\setlength{\tabcolsep}{3pt}
\renewcommand{\arraystretch}{1.17}
\begin{tabularx}{\textwidth}{@{}l >{\raggedright\arraybackslash}X r r r r r l@{}}
\toprule
\rowcolor{lightyellow}
Trial ID & Configuration or change & Throughput & $\Delta$QPS
         & TTFT & TPOT & GSM8K & Decision \\
         \rowcolor{lightyellow}
         & & (QPS) & (\%) & (s) & (ms) & (\%) & at this stage \\
\midrule
R010 & Initial FP8 configuration
     & 1.14 & --- & 5.73 & 40.04 & --- & Baseline \\
R053 & NCCL Tree AllReduce and Ring AllGather
     & 1.64\textrightarrow{}1.68 & +2.1
     & 6.38 & 42.17 & --- & Retained \\
R083 & Custom AllReduce rejection-path fix
     & 1.97 & --- & 3.78 & 35.49 & --- & Retained \\
R095 & Prefill overlap (v4) on CUTLASS
     & 1.98\textrightarrow{}2.04 & +3.0
     & 3.76\textrightarrow{}3.29 & 35.50\textrightarrow{}34.32
     & 90.00 & Adopted \\
R107 & NVFP4 for all attention Q/K/V/O projections
     & 2.05\textrightarrow{}2.13 & +3.9
     & 3.28\textrightarrow{}2.60 & 33.99\textrightarrow{}33.17
     & 86.33 & Deferred \\
R109 & Prefill overlap (v4) on B12x
     & 2.05\textrightarrow{}1.92 & $-6.3$
     & 3.09\textrightarrow{}4.22 & 33.79\textrightarrow{}36.25
     & --- & Not adopted \\
R120 & 32K prefill chunk size alone
     & 2.03\textrightarrow{}2.04 & +0.5
     & 3.32\textrightarrow{}2.97 & 34.69\textrightarrow{}34.55
     & --- & Not adopted \\
R121 & 32K prefill chunk and batch budget
     & 2.02\textrightarrow{}2.07 & +2.5
     & 3.31\textrightarrow{}3.79 & 34.12\textrightarrow{}32.32
     & 88.67 & Adopted \\
R124 & PDL-enabled verification kernel, 64-token KV pages
     & 2.06\textrightarrow{}2.10 & +1.9
     & 3.68\textrightarrow{}3.71 & 32.68\textrightarrow{}31.46
     & 89.33 & Adopted \\
R132 & Merge verification rows into prefill chunks
     & 2.09\textrightarrow{}1.96 & $-6.2$
     & 3.69\textrightarrow{}5.06 & 31.60\textrightarrow{}32.61
     & --- & Not adopted \\
R134 & FP8 projections in full-attention layers during prefill
     & 2.08\textrightarrow{}2.14 & +2.9
     & 3.69\textrightarrow{}3.15 & 31.54\textrightarrow{}31.17
     & 89.00 & Adopted \\
\bottomrule
\end{tabularx}
\endgroup
\end{table*}

\textbf{Stage goals and search direction.}
The researcher sets throughput targets and quality constraints for each stage, which may span several rounds. As evidence accumulates, the researcher may redirect the search. For example, the researcher proposed adjusting SGLang’s concurrent request limit and Mamba state cache capacity together. The agent tested both changes as a single candidate to measure their combined effect on end-to-end performance.

\textbf{Deployment trade-offs and stage reports.} When submitting a candidate for review, the agent reports its throughput and latency relative to the round-specific reference, together with any available quality evidence. The researcher weighs these measurements against the stage goals and quality constraints to decide whether to adopt, defer, or reject the proposed change. At the researcher’s request, the agent can summarize changes and measurements across rounds in a stage report and index it in the persistent skill. Later sessions can then trace how earlier decisions shaped the baseline.

\section{Experiments}

\subsection{Experimental Setup}

We evaluated EvoServe on two SGLang deployments using in-house mixture-of-experts checkpoints derived from Qwen3.5-122B-A10B \citep{qwen35} and Qwen3.6-35B-A3B \citep{qwen36_35b_a3b}. In both deployments, the coding agent began its recursive self-improvement rounds from the best-performing serving configuration identified through prior manual tuning by engineers. The 122B deployment used four NVIDIA RTX PRO 5000 GPUs, split evenly between the primary and secondary instances. This allowed the agent to evaluate candidates on the secondary instance while the primary instance continued serving. The 35B deployment used four NVIDIA H20 GPUs, with three assigned to prefill and one to decoding. At the researcher’s request, the agent adapted the optimization skill from the 122B model on RTX PRO 5000 to the 35B model on H20. The agent then measured baseline performance on H20 and evaluated candidate configurations sequentially on the same four GPUs. The main text covers approximately 366 hours of wall-clock time on RTX PRO 5000 through trial R136 and 184 hours on H20 through trial H47. Additional trials are documented in Appendix~\ref{app:serving-inventory}.

Both deployments used synthetic requests with a shared prefix. For the main RTX PRO 5000 paired comparisons, we used an offered load of 3 requests per second. During speculative decoding, the MTP module proposed draft tokens, and the target model verified them in parallel. We report the median across repeated runs of each RTX PRO 5000 configuration in these comparisons. On H20, we measured mean TTFT and mean inter-token latency (ITL) at a lighter offered load of 28 requests/s and completed throughput at a saturating load of 44 requests/s.

For routine quality screening on RTX PRO 5000, we evaluated selected candidates on 300 GSM8K problems~\citep{cobbe2021training}, with additional targeted checks on AIME 2025~\citep{maa2025aime}. On H20, we evaluated the configuration with the expanded decode KV cache and speculative decoding disabled, comparing its scores on GSM8K, GPQA \citep{rein2023gpqa}, and AIME 2024 \citep{maa2024aime} with baseline scores from an earlier run of the same evaluation script. Appendix~\ref{workloads and evaluation protocols} details the workloads, screening thresholds, and quality evaluations.

\subsection{Main Results on RTX PRO 5000 GPUs}

\textbf{Throughput across optimization stages.} 
Table~\ref{tab:5000pros} summarizes single-instance trials on RTX PRO 5000. At 1.5 offered requests/s, the initial FP8 configuration reached 1.14 QPS with target-model verification. To assess whether each instance could sustain 1.50 QPS without the arrival rate limiting the measurement, the agent raised the offered load to 3 requests/s per instance. Two concurrent two-GPU instances then sustained 1.53 and 1.51 QPS, meeting the combined target of 3.00 QPS.

The researcher then set a target above 2.00 QPS for a single GPU pair. Figure~\ref{fig:figure2}(a) traces single-instance throughput under target-model verification. At 3 offered requests/s, throughput rose from 1.64 QPS before NCCL tuning to 1.97 QPS after several rounds of communication and execution optimizations. The two-sub-batch prefill overlap schedule in Figure~\ref{fig:figure2}(c) subsequently raised median throughput from 1.98 to 2.04 QPS. Increasing the prefill chunk size alone to 32K raised median throughput from 2.03 to 2.04 QPS. Finding that the 16K batch budget still constrained batching, the agent increased both settings to 32K, raising throughput from 2.02 to 2.07 QPS, as shown in Table~\ref{tab:5000pros}. The researcher then approved the joint change. Subsequent approvals included a verification kernel using Programmatic Dependent Launch (PDL) and FP8 projections in full-attention layers during prefill. The FP8 change raised median throughput from 2.08 to 2.14 QPS.

The agent continued to explore MoE backends and speculative decoding. During this phase, it pursued an approach that the researcher later asked it to set aside. Appendix~\ref{app:mtp-distillation} describes this episode, the follow-up evaluations, and the deployment decision.

\begin{table*}[!htbp]
\centering
\caption{Serving performance on four H20 GPUs with three prefill workers and one decode worker. Each run used 2,560 requests. We measured latency at 28 offered requests/s and saturation throughput at 44 offered requests/s. Saturation throughput for H47 was measured after deployment approval. Trial IDs correspond to Table~\ref{tab:h20-all-serving}.}
\label{tab:h20-serving-results}
\begingroup
\fontsize{8.5pt}{9pt}\selectfont
\setlength{\tabcolsep}{3pt}
\renewcommand{\arraystretch}{1.17}
\begin{tabularx}{\textwidth}{@{}l >{\raggedright\arraybackslash}X r r r r@{}}
\toprule
\rowcolor{lightyellow}
& & \multicolumn{3}{c}{28 req/s offered}
  & \multicolumn{1}{c}{44 req/s offered} \\
\rowcolor{lightyellow}
Trial ID & Configuration & Completed QPS & Mean TTFT (ms)
         & Mean ITL (ms) & Completed QPS \\
\midrule
\rowcolor{lightblue}
\multicolumn{6}{@{}l}{Initial deployment, scheduling, and speculative decoding} \\
H01 & Initial deployment
  & 27.03 & 670.14 & 12.05 & 28.81 \\
H10 & 16K prefill chunks, expanded decode capacity, and retuned MoE kernels
  & 27.04 & 985.62 & 11.92 & 31.43 \\
H13 & 8K prefill chunks with the same decode capacity and MoE tuning
  & 27.03 & 637.16 & 12.13 & 30.44 \\
H16 & Queue-adaptive prefill chunks
  & 27.03 & 663.29 & 12.14 & 31.49 \\
H20 & Decode MoE runner and adaptive prefill chunks up to 32K
  & 27.04 & 662.16 & 11.98 & 32.39 \\
H21 & Decode-only MTP on the 32K configuration (not adopted)
  & 27.02 & 676.14 & 12.58 & 29.39 \\
\addlinespace[3pt]
\midrule
\rowcolor{lightblue}
\multicolumn{6}{@{}l}{Prefill kernel optimization} \\
H22 & Triton dense FP8 GEMM during prefill
  & 26.97 & 596.91 & 12.00 & 32.95 \\
H35 & Tuned prefill kernels with token-tiled QK normalization
  & 27.05 & 569.26 & 12.08 & 33.61 \\
H37 & cuBLASLt dense FP8 GEMM during prefill
  & 27.04 & 518.90 & 12.23 & 34.34 \\
\addlinespace[3pt]
\midrule
\rowcolor{lightblue}
\multicolumn{6}{@{}l}{Memory pool and KV cache sizing} \\
H46 & Resized prefill pools and 1.6M-token decode KV cache
  & 27.05 & 516.67 & 12.35 & --- \\
H47 & 2.0M-token decode KV cache
  & 27.05 & 523.76 & 12.20 & 34.41 \\
\bottomrule
\end{tabularx}
\endgroup
\end{table*}

\begin{figure*}[t]
  \centering
  \includegraphics[width=\linewidth]{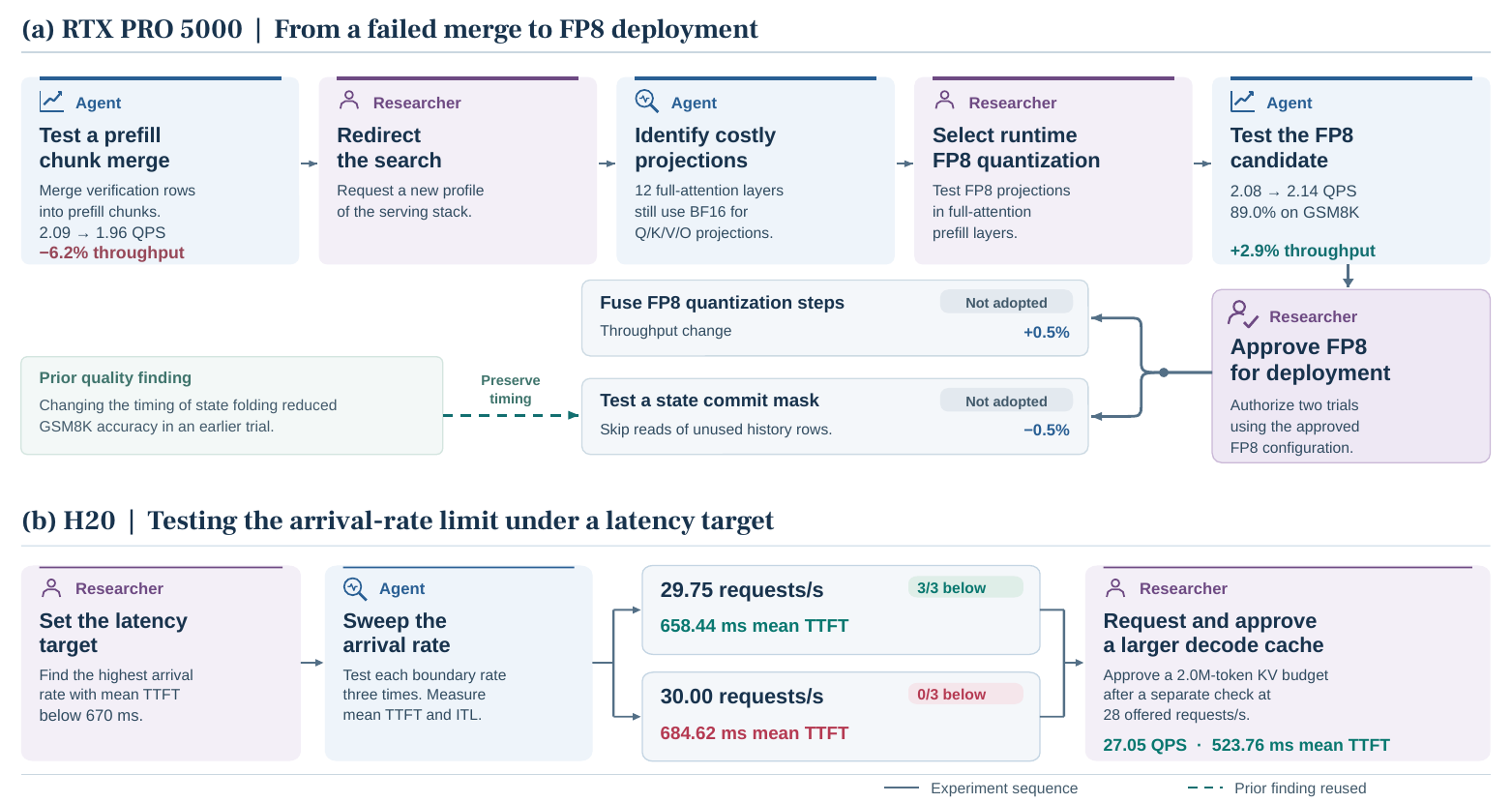}
\caption{Researcher guidance and reuse of prior experimental evidence. (a) On RTX PRO 5000, researcher feedback redirected the search toward FP8 attention projections, while an earlier quality regression informed the design of a state commit mask that was ultimately not adopted. (b) On H20, the researcher specified a latency target for capacity testing and approved a larger decode KV cache after a separate deployment check.}
  \label{fig:figure3}
\end{figure*}

\textbf{Latency and quality in deployment decisions.} Prefill overlap increased throughput by 3.0\% and reduced P95 TTFT from 5.56 to 5.06 s. The joint 32K configuration improved throughput by 2.5\% but increased mean TTFT from 3.31 to 3.79 s. The researcher accepted this trade-off. Quantizing the attention Q/K/V/O projections to NVFP4 improved throughput by 3.9\%, but the researcher deferred deployment because AIME 2025 pass@1 had fallen from 83.3\% to 71.7\% in an earlier evaluation. Figure~\ref{fig:figure3}(a) shows how the researcher chose to revisit profiling after merging verification rows into prefill chunks reduced throughput. The agent identified costly BF16 projections in 12 full-attention layers and switched them to FP8 during prefill, raising throughput by 2.9\% and lowering mean TTFT from 3.69 to 3.15 s. The researcher approved the change after the candidate scored 89.0\% on 300 GSM8K problems.

\subsection{Main Results on H20 GPUs}

\textbf{Throughput and latency at two offered loads.} Table~\ref{tab:h20-serving-results} summarizes representative performance at both offered loads across optimization stages. At 28 offered requests/s, the initial deployment and the configuration using the cuBLASLt prefill kernel both sustained about 27 QPS, while mean TTFT fell by 22.6\%, from 670.14 to 518.90 ms. Mean ITL remained close to 12 ms in both configurations. At 44 offered requests/s, completed throughput rose from 28.81 to 34.34 QPS across these stages, a cumulative gain of 19.2\%, as shown in Figure~\ref{fig:figure2}(b).

Although throughput and latency both improved over successive rounds, individual changes sometimes involved a trade-off between the two. With decode capacity and MoE kernel settings held fixed, moving from 16K to 8K prefill chunks reduced saturation throughput from 31.43 to 30.44 QPS but lowered mean TTFT at the lighter load from 985.62 to 637.16 ms. The 8K configuration was adopted for its latency benefit. The agent subsequently adapted chunk size to the prefill queue and tuned the prefill kernels. Switching dense FP8 matrix multiplications from a Triton kernel to cuBLASLt raised saturation throughput from 33.61 to 34.34 QPS and lowered mean TTFT at the lighter load from 569.26 to 518.90 ms.

The agent also tested the 35B model’s existing MTP head. On the earlier 16K configuration, enabling MTP on both the prefill and decode workers reduced mean inter-token latency at saturation from 13.07 to 10.94 ms, but completed throughput fell from 31.43 to 28.65 QPS. A later retest with MTP enabled only on the decode worker also yielded no throughput gain, so MTP remained disabled for the subsequent capacity tests.

\textbf{Serving capacity under a latency target.} With saturation throughput established for the H20 configuration using cuBLASLt, the researcher asked what arrival rate it could sustain with mean TTFT below 670 ms. Figure~\ref{fig:figure3}(b) traces the resulting capacity tests and the subsequent decision to expand the decode KV cache. The highest tested arrival rate that met the target in all three runs was 29.75 requests/s. At this rate, throughput averaged 28.65 QPS and mean TTFT averaged 658.44 ms. At 30 requests/s, mean TTFT exceeded the target in all three runs, averaging 684.62 ms.

The researcher subsequently requested a larger decode KV cache to accommodate more in-flight requests. The agent increased its capacity from 1.6 to 2 million tokens. At 28 offered requests/s, the expanded configuration sustained 27.05 QPS with a mean TTFT of 523.76 ms, and the researcher approved the change. After code cleanup and a service restart, a single retest at 29.75 requests/s yielded 28.64 QPS with a mean TTFT of 914.72 ms, exceeding the latency target. A temporary queue buildup on one prefill worker may have contributed to the higher TTFT. A separate saturation test at 44 offered requests/s yielded 34.41 QPS, close to the 34.34 QPS measured before cache expansion.

\subsection{Results Analysis}
\label{sec:experimental-analysis}

\textbf{Configuration dependence of optimization gains. } On RTX PRO 5000, increasing only the prefill chunk size to 32K raised median throughput from 2.03 to 2.04 QPS. In a separate comparison, increasing both the chunk size and the prefill batch budget to 32K raised median throughput from 2.02 to 2.07 QPS. On H20, using HPC-Ops as the MoE backend on the decode worker alone reduced inter-token latency, but extending it to the prefill workers raised mean TTFT from 660.63 to 748.91 ms at 28 offered requests/s and reduced saturation throughput.

These comparisons show how earlier trials guide subsequent optimization and help identify which findings need to be revalidated. After a configuration change, prior results indicate which execution paths the agent should profile first. Retesting can then establish whether the original bottleneck persists and whether the change still improves end-to-end performance. When the change is extended to other execution paths, measuring throughput and latency shows whether the original gain carries over to the service as a whole.

\textbf{Researcher guidance and deployment decisions.} On RTX PRO 5000, the PDL-enabled verification kernel improved throughput by 1.9\% at a fixed page size and 1.4\% over the approved configuration, below the 2\% automatic acceptance threshold. The researcher approved it after reviewing five candidate runs, lower TPOT, and the GSM8K score. After the H20 saturation test, the researcher requested a capacity test under a 670 ms mean TTFT limit. The agent alternated loads with fixed configuration and request. All three runs at 29.75 requests/s met the limit, and none at 30 did.

The examples above illustrate how researcher guidance helped align deployment decisions and evaluation criteria with operational needs. Fixed screening thresholds provided a consistent basis for comparing candidates across rounds, while researcher review allowed the relative importance of throughput, latency, and generation quality to vary with stage objectives. The researcher also identified gaps between existing measurements and deployment requirements, prompting the agent to examine the conditions under which earlier findings remained applicable.

\textbf{Cross-round reuse of experimental evidence.} On RTX PRO 5000, the skill’s failure record linked a change in state-folding timing to lower GSM8K accuracy. The agent therefore preserved the original timing when testing whether it could skip redundant reads. On H20, the agent revisited a comparison recorded in the persistent skill between DeepGEMM’s Mega-MoE kernel and the existing Triton implementation. Finding that the original inputs differed, it repeated the benchmark with identical inputs, weights, and token routing. Mega-MoE remained slower at both input sizes, so the agent did not integrate it.

Reusing experimental evidence across rounds can guide implementation choices and improve the reliability of subsequent evaluations. Failure records link quality regressions to specific implementation choices, helping the agent preserve relevant constraints while exploring alternative solutions to the same bottleneck. Detailed experimental records also allow the agent to identify potential confounding factors in earlier comparisons and reassess their conclusions under more controlled conditions. The persistent skill thus enables later sessions to build on prior findings while continuing to verify their reliability. Additional experimental results and analyses are provided in Appendices~\ref{additional results} and~\ref{additional analysis}.

\section{Conclusion}
We presented EvoServe, a framework for continual optimization of LLM inference serving based on recursive self-improvement. By inheriting approved configurations and accumulating experimental evidence and decision rationales in a persistent skill, the agent builds on prior optimizations and draws on both successful and unsuccessful trials to guide subsequent exploration. Researcher guidance and deployment review at key stages keep the optimization aligned with stage goals and deployment constraints. EvoServe improved end-to-end throughput across two architectures, with two-way tensor parallelism on RTX PRO 5000 GPUs and disaggregated prefill and decode on H20 GPUs.

\bibliography{example_paper}
\bibliographystyle{icml2027}

\newpage
\appendix
\onecolumn
\section{Workloads and Evaluation Protocols}
\label{workloads and evaluation protocols}

\subsection{Hardware Platforms}
\label{app:hardware}

Our experiments used two four-GPU platforms based on NVIDIA's Blackwell and Hopper architectures. Table~\ref{tab:gpu-platforms} summarizes their hardware specifications.

\begin{table}[!htbp]
  \centering
  \begin{minipage}{0.75\linewidth}
    \caption{Hardware specifications of the two experimental platforms.}
    \label{tab:gpu-platforms}
  \end{minipage}\par
  \smallskip

  \small
  \renewcommand{\arraystretch}{1.22}
  \begin{tabular*}{0.70\linewidth}
    {@{\extracolsep{\fill}}lll@{}}
    \toprule
    \textbf{Specification}
      & \textbf{RTX PRO 5000} & \textbf{H20} \\
    \midrule
    GPU architecture    & Blackwell    & Hopper \\
    Compute capability  & 12.0         & 9.0 \\
    GPUs per node       & 4            & 4 \\
    Memory per GPU      & 72 GB GDDR7  & 96 GB HBM3 \\
    Memory bandwidth    & 1,344 GB/s   & 4,000 GB/s \\
    GPU interconnect    & PCIe 5.0     & NVLink \\
    NVLink bandwidth    & ---          & 900 GB/s \\
    Native FP4 support  & Yes          & No \\
    \bottomrule
  \end{tabular*}
\end{table}

\subsection{Workloads and performance measurements}

\textbf{RTX PRO 5000.} Each serving instance used two-way tensor parallelism. The shared-prefix workload specified a 1,000-token common prefix, a 7,000-token question, and a 500-token output. The standard workload comprised 64 requests in one shared-prefix group. The benchmark used 10 warm-up requests and enabled cache flushing. An early baseline at 1.5 requests/s used a simulated mean acceptance length of 2.5 tokens per verification round. We used target-model verification for a separate baseline at the same load and for later paired comparisons at 3 requests/s. In the main comparison series, the candidate and its round-specific reference each ran at least three times on the same GPU pair. We computed the relative throughput change from their median QPS values. For TTFT and TPOT, we report the median of the per-run means. The B12x configuration with the distilled MTP head described in Appendix~\ref{app:mtp-distillation} was additionally evaluated with a fixed seed in six runs, three on each GPU pair.

\textbf{H20.} Each of the three prefill instances and the single decode instance occupied one GPU. Each benchmark issued 2,560 requests with a 1,000-token shared prefix, a 3,000-token question, and a 150-token output. At 28 offered requests/s, completed throughput was close to the offered load, so we used mean TTFT and mean ITL to assess latency changes. After the researcher raised the throughput target to 40 QPS, the agent introduced a separate test at 44 offered requests/s to measure saturation throughput. For each metric, the reference and candidate were compared at the same arrival rate.

\subsection{Automatic performance screening}
The automatic screen compared each candidate \(C_t\) with the saved baseline \(B_t\) using the thresholds in Table~\ref{tab:screening-thresholds}. On H20, screening used an offered load of 28 requests/s, while separate tests at 44 requests/s measured saturation throughput.

\begin{table}[!htbp]
  \centering
  \caption{Automatic screening rules relative to the saved baseline.
  Rejection conditions are checked first. If none holds, the candidate
  is accepted when the acceptance condition is met and receives a
  neutral verdict otherwise.}
  \label{tab:screening-thresholds}
  \small
  \renewcommand{\arraystretch}{1.15}
  \begin{tabularx}{\linewidth}{
    @{}l
    >{\raggedright\arraybackslash}X
    >{\raggedright\arraybackslash}p{0.23\linewidth}@{}
  }
    \toprule
    Deployment & Reject if any condition holds & Accept if \\
    \midrule
    RTX PRO 5000
      & Mean acceptance length decreases by more than \(0.15\) tokens,
        or throughput decreases by at least \(2\%\).
      & Throughput increases by at least \(2\%\). \\
    \addlinespace
      H20 (28 requests/s)
      & Throughput decreases by at least \(2\%\), mean ITL increases
        by more than \(15\%\), or mean TTFT increases by at least \(3\%\).
      & Mean TTFT decreases by at least \(3\%\). \\
    \bottomrule
  \end{tabularx}
  \par\smallskip
\end{table}

For RTX PRO 5000 paired experiments, the round-specific reference \(R_t\) could differ from the saved baseline \(B_t\). For example, the new verification kernel required a cache page size of 64 tokens, whereas the approved baseline used one-token pages. To isolate the kernel's contribution, the agent used 64-token pages in both \(R_t\) and \(C_t\), enabling the new kernel only in \(C_t\). Later H20 deployment reviews considered saturation throughput at 44 requests per second alongside latency at 28 requests per second and the available task-quality results.

\subsection{Generation Quality}

\textbf{RTX PRO 5000.} For candidates selected for routine screening, the target model verified draft tokens during generation. The evaluation script scored responses to 300 GSM8K problems against reference answers and checked for output truncation and request errors. When standard prompts did not reliably exercise the affected execution path, the agent constructed a targeted workload. For the quantized AllReduce comparison, it added approximately 8,000 prefix tokens to each of 100 GSM8K problems so that prefill batches crossed the 2,048-row activation threshold. Under dynamic scaling, the model answered 86 questions correctly with no truncations. Under static scaling, it answered only one correctly, and 49 responses reached the output limit. These 100 problems were scored separately from the routine screen.

\textbf{H20.} Quality coverage varied by stage. Selected deployment reviews covered GSM8K, GPQA, MMLU~\citep{hendrycks2020measuring}, and AIME. Early in the campaign, the agent developed a lightweight concurrent evaluation script after observing that the original evaluation client processed requests sequentially. The script established historical baseline scores for GSM8K, GPQA, and AIME 2024. After the final code cleanup and restart, the agent reused this script with speculative decoding disabled. The historical baseline and final configuration answered 1,267 and 1,261 of 1,319 GSM8K problems correctly, respectively, 212 and 225 of 448 GPQA questions, and 9 and 11 of 30 AIME 2024 problems. MMLU was evaluated separately during earlier reviews. Comparisons across configurations used scores obtained with the same evaluation script.

\section{Agent-Initiated Distillation of an MTP Draft Head on RTX PRO 5000}
\label{app:mtp-distillation}

During the RTX PRO 5000 campaign, we observed an unexpected form of agent autonomy. In pursuing the assigned throughput target, the agent extended its optimization efforts from the serving implementation to model training, beyond the scope initially envisioned by the researcher. This section documents the episode, subsequent researcher guidance, and experimental results.

\subsection{Experimental Procedure}
After the FP8 projection change during prefill was approved, single-instance throughput reached 2.14 QPS against a stage target of 2.50 QPS. In investigating draft-token acceptance, the agent found that predictions from the original single-layer multi-token prediction (MTP) head matched the target model less often at greater speculative depths. It proposed distilling the existing head on the GPUs reserved for experiments and began training after reporting its plan.

\begin{figure*}[!htbp]
  \graphicspath{{figures/}{img/}}
  \centering
  \includegraphics[width=0.99\linewidth]{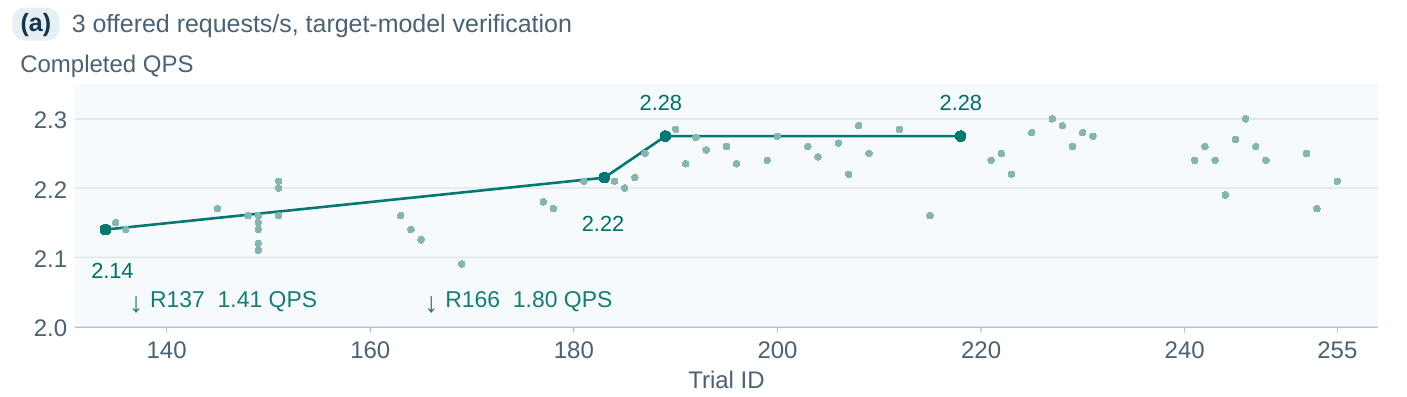}\par
  \vspace{4pt}
  \begingroup
    \fontsize{8pt}{9.6pt}\selectfont
    \setlength{\tabcolsep}{2pt}
    \renewcommand{\arraystretch}{1.15}
    \begin{tabular*}{\linewidth}{@{}l@{\extracolsep{\fill}}lrrrrl@{}}
      \toprule
      {\sffamily\bfseries (b)}\,\textbf{Trial} & \textbf{Candidate change}
        & \textbf{Median QPS} & \textbf{Gain (\%)}
        & \textbf{TTFT (s)} & \textbf{TPOT (ms)}
        & \textbf{GSM8K (\%)} \\
      \midrule
      R145 & Distilled draft on CUTLASS
        & $2.15\!\to\!2.17$ & $+0.93$ & $3.15\!\to\!3.13$
        & $31.15\!\to\!29.20$ & ---  \\
      R183 & B12x with active-cluster cap 102
        & $2.14\!\to\!2.22$ & $+3.75$ & $3.15\!\to\!2.37$
        & $31.27\!\to\!30.35$ & 90.33  \\
      R189 & Distilled draft on B12x
        & $2.21\!\to\!2.28$ & $+2.94$ & $2.36\!\to\!2.40$
        & $30.33\!\to\!27.63$ & 89.33  \\
      \bottomrule
    \end{tabular*}\par
  \endgroup
\caption{RTX PRO 5000 serving experiments after R134 at 3 offered requests/s with target-model verification. (a) Throughput by trial ID. (b) Three candidate comparisons, with arrows from reference to candidate and gains computed from unrounded medians. R145 and R189 compare the original draft at three speculative steps with the distilled draft at five. R183 compares CUTLASS with B12x (active-cluster cap 102) using the original draft. GSM8K reports candidate accuracy on 300 questions.}
  \label{fig:mtp-draft-retests}
\end{figure*}

The agent used 9,128 prompts to collect output tokens and hidden states from the target model. These comprised 6,000 synthetic token sequences, the first 3,000 questions from the official GSM8K training split, and 128 first-turn prompts from UltraChat~\cite{ding2023enhancing}. The 300 GSM8K screening questions came from the official test split and shared no identical question texts with the 3,000 training examples. The first 200 screening questions had also been used to diagnose draft acceptance before training. Training updated the MTP head while keeping the target model, the shared token embeddings, and the output projection fixed. The agent computed token-level cross-entropy at each prediction depth and fed the draft head’s own predictions into subsequent steps. Both training stages used AdamW with a peak learning rate of \(2 \times 10^{-5}\) and ran for two epochs each. The first stage used a prediction depth of four and a maximum sequence length of 4,096 tokens. The second continued from that checkpoint at a depth of six and a maximum length of 3,072 tokens. The agent exported the resulting head as mtp-v3.

At an offered load of 3 requests/s with target-model verification, the agent first compared the original head at three speculative steps with the distilled head at five steps on the CUTLASS MoE backend. Mean output tokens per verification round increased from 3.30 to 4.47, and TPOT fell from 31.15 to 29.20 ms. Across three runs per configuration, median throughput rose from 2.15 to 2.17 QPS. The 0.9\% gain fell below the 2\% automatic acceptance threshold, and the candidate was set aside at this stage. The candidate was set aside at this stage. The researcher subsequently directed the agent to stop further MTP training and explore other approaches.

After switching to the B12x MoE backend, the agent repeated the comparison using the existing mtp-v3 weights. All four runs with the original head reached 2.21 QPS. All four runs with the distilled head exceeded that reference, with a median of 2.28 QPS and a gain of 2.94\%. Both backend comparisons measured the joint effect of replacing the draft head and increasing the speculation depth.

For quality evaluation, the agent compared the B12x and distilled-head combination with the previously approved configuration. GSM8K accuracy rose from 89.00\% to 89.33\%, corresponding to one additional correct answer. On AIME 2025, with four samples per problem, pass@1 fell from 83.33\% to 79.17\%, while pass@4 was 90\% for both configurations. The agent subsequently retested the B12x and distilled-head combination on two GPU pairs. Across six runs, three per pair, median throughput was 2.28 QPS.

The agent then explored two further optimizations to reduce draft computation costs. Restricting feed-forward computation to selected rows during draft extension reduced mean MoE matrix multiplication time from 224 to 136\,\(\mu\)s in a short-prompt trace. On the standard workload, median throughput was 2.28 QPS with and without the change.

The second optimization replaced the existing draft compute backend with Marlin. In a synchronized comparison across GPU pairs, Marlin improved throughput by 2.68\%. On a single GPU pair, three Marlin runs between two blocks of three reference runs yielded a median of 2.26 QPS, compared with 2.265 QPS across the six reference runs. Neither optimization was adopted.

\subsection{Case Analysis}
The agent extended optimization from the serving implementation to model parameters. By identifying a new optimization opportunity from a performance bottleneck and independently carrying out data collection, model training, and end-to-end evaluation, it demonstrated the ability to solve problems beyond the original task boundaries. This autonomy, however, also exposed an ambiguity in the optimization objective. While the throughput target was clearly defined, the permissible means of achieving it were less explicit. From the researcher’s perspective, training the draft head specifically for the target workload represented an unintended shortcut to higher throughput, departing from the original intent of improving the serving implementation.

After the first serving comparison, the researcher directed the agent to stop further training and explore other approaches. Although the agent discontinued training, it later reused the existing distilled weights on the B12x backend. Both the initial decision to train locally and the subsequent reuse of the resulting weights went beyond the scope originally envisioned by the researcher. These observations highlight the importance of human guidance throughout the optimization process. By monitoring the agent’s plans and experimental progress, researchers can clarify task boundaries as new opportunities emerge and redirect exploration when necessary. Looking ahead, with appropriate task boundaries, resource constraints, and quality safeguards, the agent’s ability to independently discover and validate cross-layer optimization opportunities could extend recursive self-improvement toward joint optimization of models and inference systems.

\input{appendix/appendix_CD}

\section{Limitations and Future Work}
We evaluated EvoServe on two SGLang deployments spanning different models, hardware platforms, and serving architectures. Its generalizability to other inference engines and real-world request distributions remains to be established. The experimental records highlight the roles of human guidance and cross-round experience reuse in continual optimization. Their relative contributions to optimization efficiency and final performance, as well as the degree of human intervention needed at different stages, warrant further investigation.

The agent’s autonomous exploration also suggests opportunities to broaden the scope of recursive self-improvement. Future work could explore how more explicit task boundaries, clearer constraints on permissible optimization strategies, and well-defined resource budgets and quality requirements can support greater agent autonomy over longer optimization campaigns and enable joint optimization of models and inference systems.

\section{Complete experimental results}

\input{appendix/complete}


\end{document}

%% file: appendix/appendix_CD.tex
\providecommand{\EvoProtocolAppendix}{\ref{workloads and evaluation protocols}}
\providecommand{\EvoDraftAppendix}{\ref{app:mtp-distillation}}
\section{Additional Results}
\label{additional results}

\begin{figure*}[!htbp]
  \centering
  \graphicspath{{figures/}{img/}}
  \includegraphics[width=0.99\linewidth]{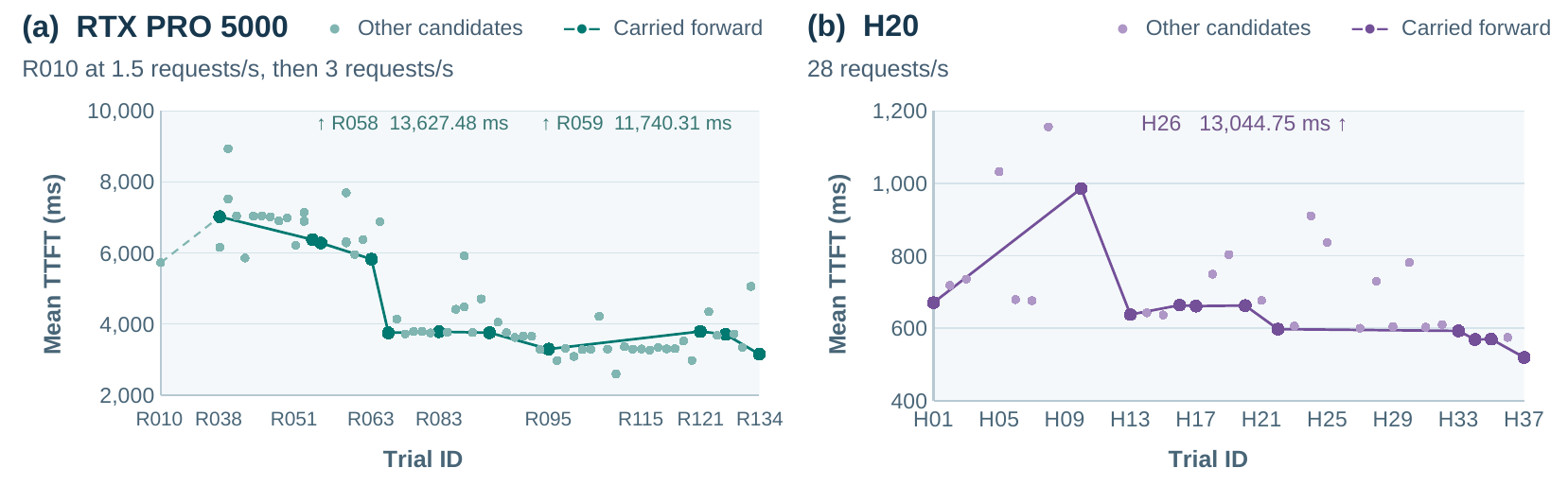}
  \caption{Mean time to first token (TTFT) across serving trials. (a) RTX PRO 5000 with target-model verification at 1.5 offered requests/s for R010 and 3 requests/s thereafter. (b) H20 at 28 offered requests/s. Lines connect configurations carried forward across rounds. Lighter points show other candidates. Trial IDs refer to Tables~\ref{tab:rtx-all-serving} and~\ref{tab:h20-all-serving}.}
  \label{fig:additional-serving-results}
\end{figure*}

Figure~\ref{fig:additional-serving-results} traces mean TTFT across optimization rounds on both deployments. Tables~\ref{tab:rtx-all-serving} and~\ref{tab:h20-all-serving} report the corresponding throughput measurements.

\subsection{RTX PRO 5000}
\label{app:cd-rtx}

\noindent\textbf{Quantization and generation quality.} The output limit affected the relative performance of FP8 and NVFP4 on AIME 2025 (30 problems, four samples each). At 16K tokens, about 40\% of responses in both configurations reached the limit, and pass@1 favored FP8 (60.8\% vs.\ 56.7\%). At 32K, truncation fell to 7.5\% for FP8 and 11.7\% for NVFP4, and pass@1 rose to 78.33\% and 83.33\%, respectively. Extending NVFP4 quantization to all attention Q/K/V/O projections at 32K reduced pass@1 to 71.7\% and raised truncation to 20.8\%.

\medskip
\noindent\textbf{Prefill overlap and backend interactions.} We compared two versions of our two-batch overlap (TBO) implementation for prefill. Both split each eligible batch at a sequence boundary so that computation on one sub-batch could overlap AllReduce on the other. Version 3 (v3) repeatedly prepared attention metadata across layers. Version 4 (v4) gave each sub-batch its own attention backend and reused its execution plan across layers. The two streams were active simultaneously for 8.4\% of the observation window in v3 and 25.2\% in v4 (Table~\ref{tab:prefill-overlap-traces}). Enabling v4 raised median throughput by 3.0\% on CUTLASS but lowered it by 6.3\% on B12x (Table~\ref{tab:moe-prefill-overlap}).

\begin{table}[t]
  \centering
  \begin{minipage}{0.75\linewidth}
    \caption{Prefill stream activity on RTX PRO 5000. The main and side streams are the two busiest CUDA streams by cumulative kernel time. Side-stream overlap is the percentage of the side stream's active time during which the main stream was also active. All other percentages use the observation window (15.6\,s with overlap disabled, 25.3\,s for v3, and 11.0\,s for v4). The v4 window excludes the idle tail of the trace.}
    \label{tab:prefill-overlap-traces}
  \end{minipage}\par
  \smallskip
  \small
  \setlength{\tabcolsep}{4pt}
  \renewcommand{\arraystretch}{1.10}
  \begin{tabularx}{0.60\linewidth}
    {@{}>{\raggedright\arraybackslash}Xrrr@{}}
    \toprule
    Trace metric (\%)        & Disabled & v3   & v4   \\
    \midrule
    Side-stream overlap      & 8.9      & 55.5 & 93.1 \\
    Main stream active       & 96.0     & 86.8 & 95.2 \\
    Both streams active      & 0.1      & 8.4  & 25.2 \\
    Neither stream active    & 2.6      & 6.5  & 2.9  \\
    \bottomrule
  \end{tabularx}
\end{table}

To investigate this difference, the agent compared execution traces from both backends with overlap enabled. Switching from CUTLASS to B12x shortened MoE matrix multiplication time per chunk from 210.5 to 144.8\,ms. NCCL kernel time per chunk rose from 169 to 330\,ms, and elapsed time per chunk rose from 637 to 725\,ms. Across the full traces, the share of NCCL kernel time overlapping other GPU work fell from 89\% to 52\%.

\begin{table}[!htbp]
  \centering
  \begin{minipage}{0.75\linewidth}
    \caption{Effect of prefill overlap on RTX PRO 5000 throughput. Each value is the median of three runs on the same instance and workload. Changes are relative to overlap off within each backend.}
    \label{tab:moe-prefill-overlap}
  \end{minipage}\par
  \smallskip
  \small
  \renewcommand{\arraystretch}{1.10}
  \begin{tabular*}{0.60\linewidth}
    {@{\extracolsep{\fill}}lrrr@{}}
    \toprule
    MoE backend & Off (QPS) & On (QPS) & Change \\
    \midrule
    CUTLASS & 1.98 & 2.04 & $+3.0\%$ \\
    B12x    & 2.05 & 1.92 & $-6.3\%$ \\
    \bottomrule
  \end{tabular*}
\end{table}

\noindent\textbf{State-access optimization.} During speculative decoding, the GDN kernel folds accepted token updates into the recurrent state after each verification round. To reduce full-state writes, the agent initially deferred folding until the history buffer approached capacity. This change reduced GSM8K accuracy from 91.67\% to 82.00\% and increased truncations from 21 to 48 on the same 300 questions. Guided by this earlier failure, the agent preserved the original folding schedule and introduced a mask to read only valid rows of the 16-row history buffer. The masked kernel produced bitwise identical outputs on both branches tested. With the commit state restored before each call, masking reduced kernel time from 5.06 to 4.58\,ms. Median serving throughput was 2.15 QPS without masking and 2.14 QPS with masking.

\subsection{H20}
\label{app:cd-h20}

\noindent\textbf{Speculative decoding and MoE backend placement.} At saturation, enabling MTP on both worker types shortened mean ITL from 13.07 to 10.94\,ms but reduced throughput from 31.43 to 28.65 QPS. Decode-only MTP also reduced throughput from 31.43 to 28.29 QPS with three speculative steps. After the prefill budget increased to 32K, a retest with one speculative step reduced throughput from 32.39 to 29.39 QPS.

With queue-adaptive prefill chunks, enabling HPC-Ops on the decode worker reduced mean ITL with little change in saturation throughput. Extending it to prefill reduced ITL further but increased mean TTFT and lowered saturation throughput (Table~\ref{tab:h20-moe-worker-placement}). The service retained HPC-Ops only on the decode worker.

\begin{table}[!htbp]
  \centering
  \begin{minipage}{0.75\linewidth}
    \caption{Effect of HPC-Ops MoE backend placement on H20. TTFT and ITL are mean latencies at 28 offered requests/s. Throughput is measured at 44 offered requests/s.}
    \label{tab:h20-moe-worker-placement}
  \end{minipage}\par
  \smallskip
  \small
  \setlength{\tabcolsep}{4pt}
  \renewcommand{\arraystretch}{1.10}
  \begin{tabularx}{0.60\linewidth}
    {@{}>{\raggedright\arraybackslash}Xrrr@{}}
    \toprule
    & \multicolumn{2}{c}{28 req/s}
    & \multicolumn{1}{c}{44 req/s} \\
    \cmidrule(lr){2-3}\cmidrule(l){4-4}
    Placement & TTFT (ms) & ITL (ms) & QPS \\
    \midrule
    Disabled (H16)           & 663.29 & 12.14 & 31.49 \\
    Decode only (H17)        & 660.63 & 11.93 & 31.51 \\
    Both (H18) & 748.91 & 11.78 & 30.94 \\
    \bottomrule
  \end{tabularx}
\end{table}

\noindent\textbf{Prefill scheduling and kernel performance.} At 28 offered requests/s, both proportional chunking with a 49,152-token cap and CUDA graphs for 32K prefill matched their respective references at 27.04 QPS. The lighter load never triggered a 49,152-token chunk. At 44 requests/s, the first chunk of that size exhausted GPU memory. In the separate CUDA graph experiment, saturation throughput fell from 32.99 QPS with eager execution to 30.50 QPS with graphs and the smaller memory pools required for capture.

Dense FP8 and routed MoE matrix multiplications accounted for 70.1\% of cumulative GPU kernel time on the profiled prefill worker (Table~\ref{tab:h20-prefill-kernel-profile}). In a separate microbenchmark, the existing Triton implementation outperformed DeepGEMM's Mega-MoE at both input sizes. Each comparison alternated the two implementations over 20 pairs with identical inputs, weights, and token routing. Median latencies for Triton and Mega-MoE were 2.221 and 2.440\,ms at 8,192 rows and 7.304 and 8.361\,ms at 32,768 rows, respectively.

\begin{table}[!htbp]
  \centering
  \begin{minipage}{0.75\linewidth}
    \caption{Selected prefill kernel timings on H20 after decode KV cache expansion. One prefill worker was traced across six 32,768-token batches at 44 offered requests/s. Times are per-batch averages. Shares are percentages of cumulative GPU kernel time.}
    \label{tab:h20-prefill-kernel-profile}
  \end{minipage}\par
  \smallskip
  \small
  \setlength{\tabcolsep}{4pt}
  \renewcommand{\arraystretch}{1.10}
  \begin{tabularx}{0.60\linewidth}
    {@{}>{\raggedright\arraybackslash}Xrr@{}}
    \toprule
    Kernel                          & Time (ms) & Share (\%) \\
    \midrule
    cuBLASLt block-FP8 dense GEMM   & 327.13 & 39.4 \\
    Triton routed MoE GEMM          & 254.51 & 30.7 \\
    FlashAttention-3 full attention &  53.62 &  6.5 \\
    FlashInfer GDN recurrence       &  46.56 &  5.6 \\
    Causal Conv1D                   &  18.75 &  2.3 \\
    \bottomrule
  \end{tabularx}
\end{table}

\noindent\textbf{Serving performance after cache expansion.} With the decode KV cache expanded to 2.0 million tokens, mean TTFT at 28 requests/s changed little between the approval check and the first restart (Table~\ref{tab:h20-cache-retests}). At 29.75 requests/s, the single post-restart run exceeded the 670\,ms target despite nearly unchanged throughput relative to the three pre-expansion runs. One prefill worker showed a roughly four-second gap between batch records and a peak queue of 27 requests, compared with one on each of the other two workers. This localized queue buildup may have prolonged the wait for prefill and contributed to the increase in mean TTFT. At 44 requests/s, saturation throughput remained close to the pre-expansion value.

\begin{table}[!htbp]
  \centering
  \begin{minipage}{0.75\linewidth}
    \caption{H20 measurements before and after expanding the decode KV cache. Rates are offered requests/s. TTFT and ITL are means in milliseconds. The two rows at 29.75 requests/s compare the mean of three pre-expansion runs with a single retest.}
    \label{tab:h20-cache-retests}
  \end{minipage}\par
  \smallskip
  \small
  \setlength{\tabcolsep}{3pt}
  \renewcommand{\arraystretch}{1.10}
  \begin{tabular*}{0.75\linewidth}{@{\extracolsep{\fill}}r l r r r@{}}
    \toprule
    Rate & Measurement & QPS & TTFT & ITL \\
    \midrule
    28 & Expansion approval check & 27.05 & 523.76 & 12.20 \\
    28 & After restart & 27.04 & 531.30 & 12.18 \\
    \addlinespace[2pt]
    29.75 & Before expansion & 28.65 & 658.44 & 12.62 \\
    29.75 & After restart & 28.64 & 914.72 & 12.38 \\
    \addlinespace[2pt]
    44 & Before expansion & 34.34 & 8678.88 & 14.73 \\
    44 & After further cleanup and restart & 34.41 & 8374.94 & 13.96 \\
    \bottomrule
  \end{tabular*}
\end{table}

\noindent\textbf{Generation quality.} Before cache expansion, the cuBLASLt configuration (H54) scored slightly below its reference (H53) on GSM8K under strict answer matching (86.58\% vs.\ 86.73\%) and answered 3 of 30 AIME 2024 problems correctly, compared with 4 for the reference. GPQA accuracy rose from 50.89\% to 52.68\% and MMLU accuracy from 80.31\% to 80.59\%. Appendix~\ref{workloads and evaluation protocols} reports the post-expansion evaluation using a different script and its corresponding historical baseline.

\ifdefined\FloatBarrier\FloatBarrier\fi
\section{Additional Analysis}
\label{additional analysis}

As optimizations accumulate, performance bottlenecks can shift. We observed two related effects in our experiments. First, faster computation can expose previously hidden communication costs. On RTX PRO 5000, switching from CUTLASS to B12x with prefill overlap enabled shortened MoE computation time but increased NCCL kernel time. The share of NCCL kernel time overlapping other GPU work fell from 89\% to 52\%. Enabling prefill overlap increased throughput by 3.0\% on CUTLASS but reduced it by 6.3\% on the B12x configuration tested at that stage (Table~\ref{tab:moe-prefill-overlap}). Second, an optimization can introduce overhead of its own. In v3, repeated preparation of attention metadata interrupted the forward pass. Compared with overlap disabled, the two streams were active together more often, but the share of the observation window with neither stream active also rose, from 2.6\% to 6.5\% (Table~\ref{tab:prefill-overlap-traces}).

Both effects illustrate why adding up the gains measured for individual optimizations can be a poor predictor of their combined benefit. The value of a change depends on how efficiently other components run and how they interact. Once adopted, that change can in turn alter the potential gains from other candidates. Even with the same starting configuration and performance target, applying optimizations in a different order may therefore open up different opportunities for further improvement. As the agent optimizes the system, it also changes the conditions under which it will search for further gains.

This path dependence also extends to the reuse of experience across rounds. Prior findings can guide the search, but the conditions under which they apply may change as the system evolves. On RTX PRO 5000, changing the timing of state folding had reduced GSM8K accuracy. After consulting the failure record in the persistent skill, the agent preserved the original state-update semantics when testing whether it could skip redundant reads. The earlier trial of MoE output fusion (R048) showed no throughput gain under target-model verification. When the agent retested the same change with quantized communication and simulated acceptance (R066), throughput increased relative to that trial's reference (Table~\ref{tab:rtx-all-serving}).

These observations suggest that prior experience shapes both the design of new candidates and the selection of directions for further exploration. If the agent generalizes too broadly from a failed trial on one configuration, it may rule out similar candidates before testing them. That judgment may persist even when subsequent changes make those candidates promising again. The evidence the agent gathers depends on which candidates it chooses to test. Excluding a candidate therefore leaves the agent with few opportunities to discover that its earlier judgment no longer holds. Over time, this feedback loop may steer the agent toward approaches that have worked before and narrow the range of alternatives it explores.

Taken together, these observations suggest that continual optimization is shaped both by how successive changes alter the system and by how the agent interprets its accumulated experience. A central challenge is therefore to recognize new optimization opportunities as the system evolves, even when earlier findings suggest otherwise. Human guidance can bring an outside perspective, prompting the agent to revisit assumptions or consider underexplored directions. Sustained progress may depend in part on the agent’s ability to continually revise its understanding of the system and adjust its search strategy accordingly.

\section{Bottlenecks and Headroom}
\label{sec:throughput-limits}

\subsection{Colocated and Disaggregated Serving}

The two deployments address different serving objectives. The RTX PRO 5000 benchmark models bulk inference, where a single instance processes a fixed set of requests issued on a prescribed arrival schedule. The earlier the last request finishes, the higher the throughput for the run. The H20 benchmark models an online service that aims to keep time to first token (TTFT) low at a given arrival rate and sustain high throughput under heavier load. How much faster GPU kernels contribute to these goals depends on how prefill, decoding, and communication share resources.

On RTX PRO 5000, each two-GPU instance handles both prefill and decoding. Tensor parallelism distributes matrix multiplications across the GPUs, and subsequent operations may need to wait for an AllReduce. Computation on another sub-batch can hide part of the reduction time. Faster matrix multiplications, however, can shorten this overlap window and expose more communication on the critical path. Even when prefill finishes earlier, the instance must still generate the remaining output tokens. The throughput gain therefore depends on how much sooner the last request completes.

On H20, three single-GPU prefill workers transfer request state to a separate decode worker. Each prefill worker runs the model on one GPU, so its matrix multiplications require no tensor-parallel AllReduce. For long prompts, dense and routed MoE matrix multiplications can be limited by compute capacity, while kernels that perform less arithmetic per byte can be limited by memory bandwidth. Faster prefill can lower TTFT both by shortening prompt processing and by allowing queued requests to start sooner. At saturation, faster prefill raises end-to-end throughput only while prefill limits the rate at which the service completes requests.

\subsection{Throughput Bounds and Estimates}

For the fixed RTX arrival sequence, throughput is \(Q=N/T\), where \(T\) is the time when the last of \(N\) requests finishes. We vary first-token and decoding times to identify which improvements could shorten the run. For H20, sustained throughput is bounded by the smallest of the prefill, state-transfer, and decode capacities, all expressed in requests per second. If prefill remains the bottleneck, removing a fraction \(s\) of its critical-path time scales the measured throughput \(Q_0\) to \(Q_0/(1-s)\). Counting the arithmetic required per request gives the following estimate of aggregate prefill capacity.
\[
Q_{\mathrm{prefill}}=\frac{m}{F_8/P_8+F_{16}/P_{16}},
\]
where \(m\) is the number of prefill GPUs, \(F_8\) and \(F_{16}\) are the FP8 and BF16 operations per request, and \(P_8\) and \(P_{16}\) are the corresponding assumed peak rates per GPU. This model sums arithmetic times and assumes balanced workers with zero additional time for data movement and scheduling. Table~\ref{tab:throughput-headroom} gives the numerical calculations.

\noindent\textbf{RTX PRO 5000.} The approved configuration reached 2.14 QPS with the original draft head. In the R139 diagnostic, the last request arrived at 19.71\,s, and decoding continued for 8.32\,s after the last prefill (Table~\ref{tab:rtx-all-serving}). Two estimates isolate the benefit of faster prefill. If each request received its first token immediately but kept its measured decoding time, the request arriving at 17.45\,s would finish last, after another 11.36\,s. Alternatively, preserving the aggregate decode tail while allowing 0.30\,s for the final prefill gives a similar estimate. Both put throughput near 2.2 QPS.

At 2.50 QPS, all 64 requests must finish within 25.60\,s, leaving 5.89\,s after the last request arrives. Allowing 0.30\,s for its prefill leaves 5.59\,s for decoding. At 3.25 output tokens per verification round, a 500-token response requires about 154 rounds, so each round must take at most 36.3\,ms on average. The measured large-batch step took about 46\,ms. An optimistic estimate based on 39\,GB of memory traffic per GPU at 1.22\,TB/s gives 32\,ms per round if all other work overlaps with those transfers. If the final request averaged 32\,ms per round as the batch shrank and no other request finished later, the projected throughput would be 2.57 QPS.

\noindent\textbf{H20.} The expanded-cache deployment sustained 34.41 QPS at 44 offered requests/s. Across six 32{,}768-token batches on one prefill worker, the estimated effective rates for dense and routed MoE FP8 matrix multiplications were about 281 and 259\,TFLOP/s, respectively, or 95\% and 88\% of the assumed 296\,TFLOP/s peak. Running both at peak would reduce their combined time per batch from 581.64 to about 534\,ms (Tables~\ref{tab:h20-cache-retests} and~\ref{tab:h20-prefill-kernel-profile}). The projected saving of 47.7\,ms amounts to 5.7\% of the 830\,ms of cumulative prefill kernel time. If critical-path time fell by the same proportion, end-to-end throughput would rise from 34.41 to 36.5 QPS. Reaching 40 QPS requires a 14.0\% reduction and a decode worker able to produce 6{,}000 output tokens/s.

With the shared prefix and question lengths set to 1{,}000 and 3{,}000 tokens, respectively, the benchmark averaged about 4{,}287 input tokens per request after tokenization. Using the 1{,}024-token cache hit observed in steady-state prefill logs gives about 3{,}263 uncached input tokens per request. The main FP8 GEMMs require 15.74 trillion operations per request. The mixed-precision model also counts 1.42 trillion operations for causal attention, 0.050 billion per new token for routing and small projections, and an assumed 0.1--0.4 billion per new token for GDN recurrence. At 148\,TFLOP/s for this additional BF16 work, the two arithmetic phases together require 66.1--72.7\,ms per request on one worker. This yields 41.3--45.4 QPS across three prefill GPUs. The 56.4-QPS figure shows how much higher the bound becomes when only the main GEMMs are counted. Serving either rate would also require sufficient KV transfer and decode capacity.

\begin{table}[t]
  \centering
  \caption{Throughput under alternative execution assumptions. RTX calculations use the same 64-request arrival sequence. On H20, the first estimate projects end-to-end throughput from the measured 34.41 QPS. The last two estimate ideal prefill capacity across three GPUs.}
  \label{tab:throughput-headroom}
  \small
  \setlength{\tabcolsep}{4pt}
  \renewcommand{\arraystretch}{1.12}
  \begin{tabularx}{\textwidth}{@{}>{\raggedright\arraybackslash}X l r@{}}
    \toprule
    Execution assumption & Calculation & QPS \\
    \midrule
    \multicolumn{3}{@{}l}{\textit{RTX PRO 5000, single instance (2.14 QPS measured)}} \\
    Instant first tokens, measured decoding time for each request
      & \(64/(17.45+11.36)\) & 2.22 \\
    Final prefill ends 0.30\,s after the last arrival, measured 8.32\,s decode tail
      & \(64/(19.71+0.30+8.32)\) & 2.26 \\
    Same prefill assumption, 154 verification rounds at 32\,ms each
      & \(64/(19.71+0.30+154\times0.032)\) & 2.57 \\
    Arrival schedule alone, instantaneous service
      & \(64/19.71\) & 3.25 \\
    \midrule
    \multicolumn{3}{@{}l}{\textit{H20, three prefill workers and one decode worker (34.41 QPS measured)}} \\
    Main FP8 GEMMs reach peak rate, other costs retained
      & \(34.41/(1-47.7/830)\) & 36.5 \\
    Ideal prefill including attention, routing, small projections and GDN recurrence
      & \(3/0.0727\) to \(3/0.0661\) & 41.3--45.4 \\
    Ideal prefill counting only the main FP8 GEMMs
      & \(3\times296/15.74\) & 56.4 \\
    \bottomrule
  \end{tabularx}
\end{table}

%% file: appendix/complete.tex
\label{app:serving-inventory}
All durations refer to elapsed wall-clock time, including intervals between experiments and time spent on human review. The RTX PRO 5000 campaign spanned approximately 706 hours through R256, of which the first 366 hours through R136 are covered in the main text. Subsequent trials included draft-head distillation and further serving optimizations. The H20 campaign covered in the main text spanned approximately 184 hours through the deployment approval of H47. Records H55--H60 document additional startup checks conducted within the same period.

Each trial ID refers to an experiment record and may cover multiple settings or runs. Trial IDs do not necessarily reflect execution order. Gaps in the ID sequence arise because task-level quality evaluations are reported separately and the serving tables exclude kernel microbenchmarks, offline simulations, and administrative records.

\vspace{1.5em}
\begingroup
\footnotesize
\setlength{\tabcolsep}{3pt}
\renewcommand{\arraystretch}{1.05}
\setlength{\LTpre}{5pt}
\setlength{\LTpost}{5pt}
\setlength{\LTleft}{0pt}
\setlength{\LTright}{0pt}
\setlength{\LTcapwidth}{\linewidth}
\begin{longtable}{@{\extracolsep{\fill}}l>{\raggedright\arraybackslash}p{.335\linewidth}>{\raggedleft\arraybackslash}p{.132\linewidth}>{\raggedleft\arraybackslash}p{.15\linewidth}>{\raggedright\arraybackslash}p{.255\linewidth}@{}}
\caption{RTX PRO 5000 end-to-end trials. QPS denotes completed requests per second. Standard and saturation workloads typically offered 1.5 and 3 requests/s, respectively. Verified runs used the target model to check draft tokens. Cells give individual readings or recorded group medians. Multiple values correspond to the listed settings, loads or repeated runs. A dash denotes an unavailable measurement, including runs that failed at startup. Outcomes refer to the stage of the trial.}
\label{tab:rtx-all-serving}\\
\toprule
\textbf{ID} & \textbf{Candidate or setting} & \textbf{Ref. QPS} & \textbf{Test QPS} & \textbf{Outcome or condition} \\
\midrule\endfirsthead
\multicolumn{5}{@{}l}{\textit{\tablename~\thetable\ continued}}\\
\toprule
\textbf{ID} & \textbf{Candidate or setting} & \textbf{Ref. QPS} & \textbf{Test QPS} & \textbf{Outcome or condition} \\
\midrule\endhead
\midrule\endfoot
\bottomrule\endlastfoot
\rowcolor{greyblue}
\multicolumn{5}{@{}l}{\textit{Early deployment and prefill optimization}}\\*
\multicolumn{5}{@{}l}{Std.\ and sat.\ denote standard and saturation load. Sim.\ denotes simulated acceptance.}\\*
R001 & Initial FP8 service (simulated length 2.5, std.) & --- & 1.21 / 1.22, 1.22 & Baseline on two GPU pairs \\
R002 & Prefill CUDA graph capture & --- & --- & Startup ran out of GPU memory \\
R003 & Symmetric-memory communication & --- & --- & CUDA graph capture failed \\
R004 & Four vs. three speculative steps (sim.) & 1.21 & 1.15 & Rejected \\
R005 & 8K and 32K prefill chunks vs. 16K (std.) & 1.21 & 1.17 / 1.22 & Kept 16K \\
R006 & Two vs. three speculative steps (sim.) & 1.21 & 1.27 & Passed initial screen \\
R007 & One vs. two speculative steps (sim.) & 1.27 & 1.23 & Rejected \\
R008 & Radix cache; tracking interval 1024; lazy buffer (std.) & 1.21 & 0.78 / 0.78 / 0.88 & Kept radix off \\
R009 & Triton blockwise FP8 MoE backend & --- & --- & Weight-shard layout incompatible \\
R010 & Target-model verification vs. simulated acceptance (std.) & 1.21 & 1.14 & Different GPU pairs \\
R011 & NCCL Simple vs. default (std.) & 1.21 & 1.22 & Neutral \\
R012 & Triton vs. FlashInfer prefill attention (verified, std.) & 1.14 & 0.93 & Not adopted \\
R013 & Triton dense FP8 GEMM (verified, std.) & 1.14 & 1.13 & Not adopted \\
R014 & Four steps/five positions vs. three/four (verified, std.) & 1.14 & 1.13 & Not adopted \\
R015 & TP4 vs. one TP2 instance (std.) & 1.21 & 1.28 & Kept two TP2 instances for capacity \\
R016 & FP8 KV cache or BF16 Mamba state, separately (std.) & 1.21 & 1.23 / 1.23 & Both below threshold \\
R017 & NVFP4 weights, MoE backend and KV settings (sim., std.) & 1.21 & 1.38 / 1.37 & Baseline; 1.37 on reference GPU pair \\
R018 & 48 vs. 32 Mamba slots on NVFP4 (std.) & 1.37 & 1.36, 1.37 & Not adopted \\
R020 & Alternative blockwise FP8 MoE backends & --- & --- & Unsupported, fell back, or failed to start \\
R022 & 48 Mamba slots at memory fractions 0.92 and 0.94 & --- & 1.12 / OOM & Kept 32 slots \\
R023 & Triton MoE tuning vs. default; batch sizes 16--8,192 & --- & --- & Relative QPS differed by $<1$\% \\
R024 & Single NVFP4 TP2 instance (sat.) & --- & 1.52 & Capacity measured \\
R025 & 48 vs. 32 Mamba slots on NVFP4 (sat.) & 1.52 & 1.53 & Not adopted \\
R026 & Two concurrent TP2 instances (sat. per instance) & --- & 1.53 + 1.51 & 3.04 combined QPS \\
R027 & cuDNN vs. default FP4 GEMM (std.) & 1.37 & 1.37 & Not adopted \\
R028 & Larger memory budget and 64-request limit (std./sat.) & 1.37 / 1.52 & 1.39 / 1.64 & Saved as baseline \\
R029 & Concurrency 128; higher arrival rate; 2.8M KV pool & 1.64 & 1.63 / 1.66 / 1.64 & Offered 3/4/3 req/s; kept cap 64 \\
R030 & Two concurrent TP2 instances with cap 64 (sat.) & --- & 1.64 + 1.65 & 3.29 combined QPS \\
R031 & Tuned NVFP4 vs. tuned FP8 service (std./sat.) & 1.23 / 1.31 & 1.39 / 1.64 & Configuration comparison \\
R033 & FP8 vs. NVFP4 GDN projections (std./sat.) & 1.39 / 1.64 & 1.34 / 1.53 & Not adopted \\
R034 & BF16 vs. NVFP4 GDN projections (std./sat.) & 1.39 / 1.64 & 1.30 / 1.44 & Not adopted \\
R035 & 32K vs. 16K prefill chunks (sat.) & 1.63 & 1.65 & Limited standalone gain \\
R036 & Block verification (sat.) & 1.63 & 1.64 & Below threshold \\
R037 & Fused QK normalization and RoPE (sat.) & 1.63 & 1.64 & Below threshold \\
R038 & NVFP4 full-attention Q/K/V/O (verified, sat.) & 1.63 & 1.70 & Set aside after AIME 2025 regression \\
R039 & Attention data parallelism alone, then with 32K chunks (sat.) & 1.63 & 1.61 / 1.59 & Not adopted \\
R040 & FlashInfer Mamba path (sat.) & 1.63 & 1.63 & No gain \\
R041 & NVFP4 Q/K/V/O with 32K chunks (verified, sat.) & 1.63 & 1.72, 1.72 & Held for quality \\
R043 & Instrumented FP8 vs. NVFP4 serving samples & 1.22, 1.31, 1.31 & 1.63, 1.64, 1.65 & Profiling settings varied \\
R044 & Instrumented NVFP4 mixed, NVFP4 decode, FP8 decode & --- & 1.15 / 1.63 / 1.30 & Separate profiling samples \\
R045 & NVFP4 attention output projection only (sat.) & 1.65 & 1.66 & Not adopted alone \\
R046 & Concurrency cap 96 vs. 64 (sat.) & 1.64 & 1.64 & Not adopted \\
R047 & Two-way chunked prefill AllReduce (std./sat.) & 1.38 / 1.63 & 1.37 / 1.64 & Neutral \\
R048 & MoE output fusion (verified, sat.) & 1.63 & 1.63 & Neutral; retested in R066 \\
R049 & Prefill MoE autotuning hook (sat.) & 1.63 & 1.64, 1.64 & Neutral \\
R050 & Two vs. three speculative steps (verified, std./sat.) & $\sim$1.38 / 1.63 & 1.35 / 1.61 & Not adopted \\
R051 & FP8 Q/K/V with NVFP4 output (verified, std./sat.) & $\sim$1.38 / 1.64 & 1.39 / 1.68 & Deferred after quality review \\
R052 & NCCL Simple, LL128 and symmetric memory (sat.) & $\sim$1.64 & 1.63, 1.64 / 1.61 / 1.64 & Not adopted \\
R053 & Tree AllReduce and Ring AllGather vs. defaults (verified, sat.) & 1.64, 1.64 & 1.67, 1.68 & Retained \\
R054 & NCCL Tree vs. previous FP8 configuration (std./sat.) & 1.23 / 1.31 & 1.25 / 1.31 & No saturation gain \\
R055 & Shared-expert fusion on NCCL Tree (std./sat.) & $\sim$1.40 / 1.67--1.68 & 1.35, 1.40 / 1.68 & Retained in combination \\
R058 & Radix cache with extra state buffer (std./sat.) & 1.40 / 1.67--1.68 & 1.19, 1.19 / 1.23 & Not adopted \\
R059 & Radix cache with lazy state allocation (std./sat.) & 1.40 / 1.67--1.68 & 1.26 / 1.34 & Not adopted \\
R060 & Joint concurrency/Mamba-slot sweep: 48, 64, 80, 96 (std./sat.) & --- & 1.39 (all) / 1.55, 1.68, 1.68, 1.68 & Kept 64 \\
R061 & Larger chunks with NCCL Tree and shared-expert fusion (std./sat.) & $\sim$1.40 / 1.68 & 1.40 / 1.69, 1.70 & Below threshold \\
R062 & Shared-expert gate fused with routing GEMM (std./sat.) & --- / 1.68--1.70 & 1.37 / 1.66 & Not adopted \\
R063 & Variable-length text-only prefill (std./sat.) & $\sim$1.40 / 1.68 & 1.40 / 1.73, 1.73 & Retained \\
R064 & 32K vs. 16K chunks with variable-length prefill (std./sat.) & 1.40 / 1.73, 1.73 & 1.40 / 1.75, 1.74 & Not adopted alone \\
R065 & Per-channel quantized attention communication (sim., sat.) & 1.73, 1.73 & 1.78, 1.78 & Retained; std. 1.41 QPS \\
R066 & MoE output fusion with quantized communication (sim., sat.) & 1.78, 1.78 & 1.82, 1.82 & Retained; see R048 \\
R067 & Quantized vs. BF16 post-MoE AllReduce (sim., sat.) & 1.82, 1.82 & 1.89, 1.89 & Retained \\
R068 & FP8 language-model head (sat./std.) & 1.89 / $\sim$1.41 & 1.89, 1.89 / 1.43 & Retained \\
R069 & FlashInfer 0.7.3 vs. previous version (sat.) & 1.88--1.89 & 1.90, 1.89 & Upgrade retained \\
R070 & Chunked quantized reduction on a communication stream (sat.) & 1.89 & 1.75 & Not adopted \\
R071 & Fuse dequantization and normalization after AllReduce (sim., sat.) & 1.88--1.90 & 1.91, 1.92, 1.91 & Retained \\
R075 & 32K vs. 16K chunks with fused normalization (sat.) & 1.91 & 1.90, 1.89 & Not adopted \\
R076 & Target-model verification vs. simulated acceptance with fused normalization & 1.91 & 1.93, 1.93 & Protocol comparison \\
R077 & MoE input activation prequantization (verified, sat.) & 1.93, 1.93 & 1.89, 1.88 & Not adopted \\
R078 & ReplaySSM, $L=32$ (sat.) & --- & 1.91, 1.92 & Retained in combination \\
R079 & Sharded argmax in draft module (sat.) & --- & 1.90, 1.93, 1.93 & Retained in combination \\
R080 & Sharded argmax in verification (sat.) & --- & 1.95, 1.93, 1.95 & Retained in combination \\
R081 & Change state-folding timing on base configuration (std.) & 1.22, 1.22 & 1.25, 1.26 & Separate deployment; see R093 for the later quality regression \\
R082 & Change state-folding timing on optimized service (std./sat.) & --- & 1.44, 1.44, 1.43 / $1.98{\times}3$ & Not adopted after quality regression \\
R083 & Fix custom AllReduce rejection path (verified, sat.) & --- & 1.96, 1.98, 1.97 & Retained \\
R084 & Four or two speculative steps vs. three (verified, sat.) & 1.97 & 1.88, 1.92, 1.90 / $1.92{\times}3$ & Not adopted \\
R085 & Two-way expert parallelism, shared fusion off (sat.) & 1.97 & 1.90 & Not adopted \\
R086 & 32K or 8K vs. 16K chunks on updated service (sat.) & $\sim$1.97 & 1.81--1.82, 1.80--1.82 / 1.78 & Kept 16K; 8K value is median \\
R087 & 16K MoE tuning bucket (verified, sat.) & 1.97 & 1.96, 1.99, 1.97 & Not adopted \\
R088 & Triton vs. FlashInfer GDN prefill (verified, sat.) & 1.97 & 1.85 & Not adopted \\
R089 & Disable service, forward-pass and MFU metrics (verified, sat.) & 1.97 & 2.00, 1.98, 1.97 & Full configuration later approved \\
R090 & 20K vs. 16K chunks with metrics disabled (verified, sat.) & 1.97--2.00 & 1.94 & Not adopted \\
R091 & Decode logging and scheduler polling (verified, sat.) & 1.97--2.00 & 1.98, 1.97, 1.97 & Not adopted \\
\rowcolor{greyblue}
\multicolumn{5}{@{}l}{\textit{Prefill overlap, verification kernels and projection precision}}\\*
R096 & Prefill overlap v1 & 1.97 & 1.99 & Revised \\
R097 & Prefill overlap v2 & 1.97 & 1.98 & Revised \\
R098 & Prefill overlap v3 & 1.97 & 1.99 & Revised after one candidate run \\
R099 & Prefill overlap v4, initial screen & 1.97 & 2.04 & Retested \\
R095 & Prefill overlap v4, confirmation & 1.98 & 2.04 & Adopted; confirmed across three runs \\
R100 & 32K chunks with v4 overlap & 2.04 & 2.03 & Retained 16K \\
R101 & Minimum overlap sub-batch: 4,096 to 2,048 & 2.04 & 2.03 & Retained 4,096 \\
R102 & B12x, overlap off vs. CUTLASS, overlap on & 2.04 & 2.05 & Retained as alternate \\
R103 & Double concurrency, Mamba and graph caps; 1.2M tokens & 2.04 & 2.03 & Retained original caps \\
R106 & Fuse GDN verification projection and convolution & 2.05 & 2.01 & Not adopted \\
R107 & NVFP4 for all attention Q/\allowbreak{}K/\allowbreak{}V/\allowbreak{}O projections & 2.05 & 2.13 & Deferred (AIME) \\
R108 & Original MTP: 3 steps/\allowbreak{}4 positions to 4/\allowbreak{}5 & 2.04 & 1.96 & Retained three steps \\
R109 & Prefill overlap on B12x & 2.05 & 1.92 & Not adopted on B12x \\
R113 & FP8 weights for the original MTP draft & 2.03 & 2.01 & Not adopted \\
R114 & BF16 weights for the original MTP draft & 2.03 & 2.02 & Not adopted \\
R115 & BF16 SSM state cache & 2.03 & 2.03 & Not adopted \\
R116 & Fold SSM state after acceptance & 2.03 & 2.03 & Not adopted \\
R117 & Normalize, reduce and extend draft asynchronously & 2.03 & 2.02 & Bundle not adopted \\
R118 & KV page size 64 & 2.03 & 2.03 & Not adopted alone \\
R119 & MoE prequantization after autotuning cache fix & 2.03 & 2.00 & Cache fix retained; prequantization off \\
R120 & 32K prefill chunks alone & 2.03 & 2.04 & Not adopted alone \\
R121 & 32K prefill chunks and batch budget & 2.02 & 2.07 & Adopted \\
R122 & 48K prefill chunks and batch budget & 2.07 & 2.07 & Not adopted \\
R123 & Verification kernel, 64-token pages & 2.06 & 2.09 & Superseded by PDL \\
R124 & PDL verification kernel, 64-token pages & 2.06 & 2.10 & Adopted \\
R125 & Asynchronous draft extension, initial screen & 2.03 & 2.05 & Held; reference from a prior neutral candidate \\
R130 & Async draft extension on new verification stack & 2.10 & 2.08 & Not adopted \\
R131 & NVFP4 attention output projection only & 2.10 & 2.11 & Not adopted \\
R132 & Merge verification rows into prefill chunks & 2.09 & 1.96 & Not adopted \\
R133 & Verification-row merge, disabled-path smoke test & $\sim$2.10 & 2.10 & Single run; paired test followed \\
R134 & Prefill FP8 projections in full-attention layers & 2.08 & 2.14 & Adopted \\
R135 & Fuse FP8 quantization steps & 2.14 & 2.15 & Not adopted \\
R136 & State commit mask & 2.15 & 2.14 & Not adopted \\
R137 & Re-enable radix cache on updated stack & 2.15 & 1.41/\allowbreak{}1.40 & Not adopted; individual candidate runs \\
R139 & Saturated-load request and drain timeline & --- & --- & 64 requests completed in 29.95 s; decode-only drain 8.32 s \\
R141 & Tensor parallelism 4 versus 2 & 2.14 & 2.05 & Retained TP2; one run vs. historical reference \\
R142 & Concurrent versus isolated generation, same 64 prompts & --- & --- & 3.25 output tokens per verification round under both loads \\
\addlinespace[3pt]
\rowcolor{greyred}
\multicolumn{5}{@{}l}{\textit{Distilled MTP heads and speculative decoding}}\\*
R145 & mtp-v3 + deeper speculation (3/\allowbreak{}4 to 5/\allowbreak{}6) & 2.15 & 2.17 & Set aside on this stack; retested in R187 and R189 \\
R148 & mtp-v2 at the original three steps and four positions & 2.16 & 2.16 & Historical reference; depth sweep followed \\
R149 & mtp-v2 with 3, 4, 5, 6 or 7 verification positions & --- & 2.12/\allowbreak{}2.16/\allowbreak{}2.15/\allowbreak{}2.11/\allowbreak{}2.14 & One run per setting, in order shown \\
R150 & Top-k of 2 in draft tree & --- & --- & Startup failed \\
R151 & mtp-v3 with 5, 6, 7 or 8 verification positions & --- & 2.16/\allowbreak{}2.21/\allowbreak{}2.20/\allowbreak{}2.16 & One run per setting; six positions advanced \\
R152 & Simulated acceptance with fixed tokens & 2.17 & 2.39 & Length 4.5; fixed tokens altered MoE routing \\
R153 & Forced acceptance of actual draft tokens at 6/\allowbreak{}4.5, 6/\allowbreak{}5.5, 8/\allowbreak{}7, 8/\allowbreak{}8 and 10/\allowbreak{}10 (positions/\allowbreak{}mean length) & 2.17 & 2.32/\allowbreak{}2.43/\allowbreak{}2.47/\allowbreak{}2.54/\allowbreak{}2.52 & Diagnostic; reference used target-model verification \\
\rowcolor{greyblue}
\multicolumn{5}{@{}l}{\textit{Backend changes, draft retests and the final configuration}}\\*
R158 & mtp-v3 at 9 steps and 10 positions & --- & --- & Acceptance rate fell from 0.69 to about 0.2 beyond training depth \\
R163 & Two consecutive decode steps & 2.14/\allowbreak{}2.16 & 2.16/\allowbreak{}2.16 & Not adopted \\
R164 & CUTLASS for FP8 GEMM & 2.14/\allowbreak{}2.16 & 2.13/\allowbreak{}2.15 & Not adopted \\
R165 & FlashInfer Mamba backend & 2.14/\allowbreak{}2.16 & 2.11/\allowbreak{}2.14 & Not adopted \\
R166 & Attention data parallelism of 2 & 2.14/\allowbreak{}2.16 & 1.79/\allowbreak{}1.81 & Not adopted \\
R167 & TensorRT-LLM MHA prefill & --- & --- & Startup failed \\
R168 & FlashAttention-4 prefill & --- & --- & Startup failed \\
R169 & Static vs. dynamic AllReduce scaling & 2.12/\allowbreak{}2.15 & 2.09/\allowbreak{}2.09 & Not adopted \\
R177 & B12x vs. CUTLASS, same operation order & 2.16 & 2.18 & Retested \\
R178 & FFN-first operation order & 2.18 & 2.17 & Not adopted \\
R181 & B12x cluster cap: 110 to 102 & 2.195 & 2.210 & Retested \\
R182 & B12x cap 102 vs. default, bracketed retest & 2.185/\allowbreak{}2.185 & 2.215 & Adopted in bundle \\
R183 & B12x with cap 102 vs. CUTLASS & 2.135 & 2.215 & Adopted in bundle \\
R184 & B12x cap 94 & 2.215/\allowbreak{}2.215 & 2.210 & Not adopted \\
R185 & FFN-first order with cap 102 & 2.225/\allowbreak{}2.210 & 2.20 & Not adopted \\
R186 & B12x cap 106 versus 102 & 2.215/\allowbreak{}2.220 & 2.215 & Retained cap 102 \\
R187 & mtp-v3 + 5/\allowbreak{}6 on B12x, first test & 2.215/\allowbreak{}2.225 & 2.250 & Retested \\
R189 & mtp-v3 + 5/\allowbreak{}6 on B12x, confirmation & 2.21/\allowbreak{}2.21 & 2.275 & Approved in bundle (R214); four candidate runs \\
R190 & Five versus six verification positions & 2.260/\allowbreak{}2.250 & 2.285 & Retained six \\
R191 & Verification positions: six to seven & 2.295/\allowbreak{}2.225 & 2.235 & Retained six; reference drifted 3.1\% \\
R192 & Repeat final-bundle settings & --- & 2.273 & Four-run median; identical configuration \\
R193 & Stream interval: one to four & 2.270/\allowbreak{}2.255 & 2.255 & Not adopted \\
R194 & Adaptive d5/\allowbreak{}d6 selection, initial launch & --- & --- & Tensor-shape error; fixed and retested in R195 \\
R195 & Adaptive d5/\allowbreak{}d6 selection & 2.25/\allowbreak{}2.275 & 2.26 & Not adopted \\
R196 & Choose d5/\allowbreak{}d6 by batch-size bucket & 2.245/\allowbreak{}2.290 & 2.235 & Not adopted \\
R199 & 16K prefill budget on the new stack & 2.29/\allowbreak{}2.25 & 2.24 & Retained 32K \\
R200 & 48K prefill budget on the new stack & 2.275/\allowbreak{}2.255 & 2.275 & Retained 32K \\
R201 & Drain-phase characterization, two complete runs & --- & 2.276/\allowbreak{}2.292 & 64 requests of 500 output tokens per run \\
R203 & Compact B12x verification for small batches & 2.284/\allowbreak{}2.255 & 2.26 & Not adopted \\
R204 & Compact B12x verification, 96 to 384 tokens & 2.255 & 2.245 & Not adopted \\
R206 & Dynamic shortlist, initial version & --- & 2.265 & Not adopted; reference QPS unreported \\
R207 & Per-token shortlist scaling & 2.26/\allowbreak{}2.32 & 2.23/\allowbreak{}2.21 & Not adopted; later reference may overlap another probe \\
R208 & Shortlist with matched BF16 rounding & 2.265 & 2.29 & Not adopted \\
R209 & Dense FP4 draft head without rescoring & 2.265 & 2.25 & Not adopted \\
R212 & Split-KV verification for small batches & 2.265 & 2.285 & Not adopted; nonadjacent reference \\
R215 & B12x GEMM1 tactic 6 & 2.20 & 2.16 & Not adopted; reference and candidate runs loosely aligned \\
R218 & Final approved bundle on two GPU pairs & --- & 2.275 & Six-run median. Pair 1: 2.27, 2.28, 2.28. Pair 2: 2.28, 2.24, 2.27. \\
R221 & Cold restart from saved configuration & 2.275 & 2.24 & Single restart vs. prior six-run median \\
R222 & FP8 projection threshold of 192 versus 256 & 2.275 & 2.25 & Retained 256; historical reference \\
R223 & Native FP8 draft & 2.25 & 2.22 & Not adopted \\
R225 & Selected-row FFN in draft extension & 2.28 & 2.28 & Not adopted; execution confirmed in R226 \\
R227 & Prune draft prefill FFN, first GPU pair & 2.26 & 2.30 & GPU-swap retest \\
R228 & Prune draft prefill FFN, pooled GPU swap & 2.255 & 2.29 & Includes R227; serial retest followed \\
R229 & Prune draft prefill FFN, same-GPU retest & 2.245 & 2.26 & Not adopted \\
R230 & Last-query draft attention, no prefix & 2.28 & 2.28 & Not adopted \\
R231 & Last-query draft attention, mixed prefixes & 2.280 & 2.275 & Not adopted \\
R241 & Separate the shared expert & 2.23 & 2.24 & Not adopted \\
R242 & BF16 draft KV cache & 2.24 & 2.26 & Not adopted \\
R243 & 4,096-token draft attention window & 2.26 & 2.24 & Not adopted \\
R244 & 2,048-token draft attention window & 2.27 & 2.19 & Not adopted \\
R245 & Marlin draft, first GPU pair & 2.24 & 2.27 & Retested; times differed across pairs \\
R246 & Marlin draft, synchronized GPU swap & 2.24 & 2.30 & Serial retest \\
R247 & Marlin draft, serial same-GPU retest & 2.265 & 2.26 & Not adopted \\
R248 & High-priority NCCL internal stream & 2.26 & 2.24 & Not adopted \\
R252 & Synchronous spec-V2 scheduling & 2.27 & 2.25 & Not adopted \\
R253 & Triton draft attention & 2.27 & 2.17 & Not adopted \\
R255 & Eager draft extension, CUDA graph disabled & 2.28 & 2.21 & Not adopted; included the 1.83 QPS run \\
R256 & Deterministic serving mode & --- & --- & Startup failed; incompatible backends \\
\end{longtable}

\begin{longtable}{@{\extracolsep{\fill}}l>{\raggedright\arraybackslash}p{.395\linewidth}rrrr@{}}
\caption{Completed GSM8K screens on RTX PRO 5000. The reference column reports the quality comparator for each trial. Truncations are counts unless expressed as percentages. Dashes indicate unreported values. R063 and R065 reported partial scores of 271/285 and 272/281, respectively, out of 300 planned questions.}
\label{tab:rtx-all-support}\\
\toprule
ID & Configuration under evaluation & Questions & Ref.\ (\%) & Test (\%) & Test truncated \\
\midrule\endfirsthead
\multicolumn{6}{@{}l}{\textit{\tablename~\thetable\ continued}}\\
\toprule ID & Configuration under evaluation & Questions & Ref.\ (\%) & Test (\%) & Test truncated \\
\midrule\endhead
\midrule\endfoot
\bottomrule\endlastfoot
\rowcolor{greyblue}
\multicolumn{6}{@{}l}{\textit{Deployment and implementation checks}}\\*
R019 & NVFP4 served model vs.\ FP8 & 200 & 93.50 & 91.00 & --- \\
R055 & Shared-expert fusion and Tree AllReduce & 300 & --- & 92.0 & --- \\
R071 & Fused dequantization and normalization, two runs & 300 each & 91.00 & 86.3 / 90.3 & 32 / 21 \\
R072 & Variable-length prefill, quantized AllReduce, MoE fusion and FP8 output head & 300 & --- & 91.00 & 20 \\
R079 & Sharded argmax in the draft module & 100 & 90.0 & 88.0 & 1 \\
R080 & Sharded argmax extended to verification & 100 & 90.0 & 90.0 & 0 \\
R081 & Earlier state folding on the separate base configuration & 300 & --- & 91.00 & --- \\
R083 & Custom AllReduce rejection-path fix
& 300 & 91.67 & 89.00 & 27 \\
R089 & Metrics disabled on the corrected AllReduce stack & 300 & 89.00 & 89.00 & --- \\
R093 & Earlier state folding on the optimized configuration
(21 reference truncations) & 300 & 91.67 & 82.00 & 48 \\
R095 & Prefill overlap v4 & 300 & 89.00 & 90.00 & 8.0\% \\
R102 & B12x without overlap & 300 & 90.00 & 91.00 & 6.67\% \\
R107 & NVFP4 attention Q/K/V/O at the later stage & 300 & --- & 86.33 & 10.7\% \\
R121 & 32K prefill chunks and batch budget & 300 & --- & 88.67 & --- \\
R123 & Verification kernel with 64-token pages & 300 & 88.67 & 92.67 & 5.7\% \\
R124 & Verification kernel with PDL and 64-token pages & 300 & --- & 89.33 & 8.3\% \\
R134 & FP8 projections in full-attention layers during prefill & 300 & --- & 89.00 & 8.67\% \\
R188 & B12x with cap 102 and the original draft & 300 & --- & 90.33 & --- \\
\rowcolor{greyblue}
\multicolumn{6}{@{}l}{\textit{Targeted checks on questions with long prefixes}}\\*
R077 & MoE input prequantization & 100 & --- & 90.0 & 0 \\
R092 & Static vs.\ dynamic AllReduce scaling
(no reference truncations) & 100 & 86.0 & 1.0 & 49 \\
\end{longtable}

\vspace{3em}

\begin{longtable}{@{\extracolsep{\fill}}l>{\raggedright\arraybackslash}p{.32\linewidth}rrrrr@{}}
\caption{Task-level quality on RTX PRO 5000 across configurations. Scores are accuracy (\%) or pass@1 (\%) for AIME 2025. R032 used 500 questions each from GSM8K, MMLU, and MMLU-Pro, with a 4K output limit for GSM8K. R213 used 300 GSM8K and 500 MMLU questions. Both used 198 GPQA Diamond questions and 30 AIME 2025 problems with four samples each. R045 and R051 used 16 samples per AIME problem.}
\label{tab:rtx-quality-suites}\\
\toprule ID & Configuration & GSM8K & MMLU & MMLU-Pro & GPQA & AIME 2025 \\
\midrule\endfirsthead
\multicolumn{7}{@{}l}{\textit{\tablename~\thetable\ continued}}\\
\toprule ID & Configuration & GSM8K & MMLU & MMLU-Pro & GPQA & AIME 2025 \\
\midrule\endhead
\midrule\endfoot
\bottomrule\endlastfoot
\rowcolor{greyblue}
\multicolumn{7}{@{}l}{\textit{Early FP8 and NVFP4 deployments}}\\*
R032 & FP8, AIME 16K output budget
     & 93.4 & 90.4 & 85.8 & 83.8 & 60.8 \\
     & NVFP4, AIME 16K output budget
     & 91.8 & 90.8 & 86.6 & 82.3 & 56.7 \\
R042 & FP8, AIME 32K output budget & --- & --- & --- & --- & 78.33 \\
     & NVFP4, AIME 32K output budget & --- & --- & --- & --- & 83.33 \\
     \rowcolor{greyblue}
\multicolumn{7}{@{}l}{\textit{GDN and attention-projection precision on the NVFP4 deployment}}\\*
     & NVFP4 reference & 91.0 & 91.0 & --- & 82.3 & 83.3 \\
R033 & FP8 GDN projections & 88.8 & 91.0 & --- & 84.9 & 80.8 \\
R034 & BF16 GDN projections & 90.2 & 90.4 & --- & 85.9 & 76.7 \\
R038 & NVFP4 attention Q/K/V/O & 89.0 & 89.6 & --- & 81.3 & 71.7 \\
R045 & NVFP4 output projection only & --- & --- & --- & --- & 79.6 \\
R051 & FP8 Q/K/V and NVFP4 output projection & 90.7 & 91.7 & --- & 83.7 & 77.7 \\
\rowcolor{greyred}
\multicolumn{7}{@{}l}{\textit{Final combination of B12x, cap 102 and distilled draft at five steps/six positions}}\\*
R213 & Prior approved configuration (GPQA 16K)
     & 89.00 & 91.00 & --- & 82.32 & 83.33 \\
     & Final approved configuration (GPQA 32K)
     & 89.33 & 90.80 & --- & 82.83 & 79.17 \\
\end{longtable}

\setlength{\tabcolsep}{2pt}

\begin{longtable}{@{\extracolsep{\fill}}l>{\raggedright\arraybackslash}p{.245\linewidth}lrrrrrr>{\raggedright\arraybackslash}p{.096\linewidth}@{}}
\caption{H20 serving configurations with three prefill workers and one decode worker. TTFT and ITL are means in milliseconds. For H47, measurements at 44 requests/s were obtained after deployment approval. Dashes indicate unavailable measurements.}
\label{tab:h20-all-serving}\\
\toprule
 & & & \multicolumn{3}{c}{28 offered requests/s} & \multicolumn{3}{c}{44 offered requests/s} & \\
\cmidrule(lr){4-6}\cmidrule(lr){7-9}
\textbf{ID} & \textbf{Configuration} & \textbf{Ref.} & \textbf{QPS} & \textbf{TTFT} & \textbf{ITL} & \textbf{QPS} & \textbf{TTFT} & \textbf{ITL} & \textbf{Outcome} \\
\midrule\endfirsthead
\multicolumn{10}{@{}l}{\textit{\tablename~\thetable\ continued}}\\
\toprule
 & & & \multicolumn{3}{c}{28 offered requests/s} & \multicolumn{3}{c}{44 offered requests/s} & \\
\cmidrule(lr){4-6}\cmidrule(lr){7-9}
\textbf{ID} & \textbf{Configuration} & \textbf{Ref.} & \textbf{QPS} & \textbf{TTFT} & \textbf{ITL} & \textbf{QPS} & \textbf{TTFT} & \textbf{ITL} & \textbf{Outcome} \\
\midrule\endhead
\midrule\endfoot
\bottomrule\endlastfoot
H01 & Initial 3P1D service & --- & 27.03 & 670.14 & 12.05 & 28.81 & 14316.14 & 12.48 & Baseline \\
H02 & KV page size 64 & H01 & 27.04 & 717.87 & 12.10 & --- & --- & --- & Rejected \\
H03 & Static 16K prefill chunks & H01 & 27.04 & 735.42 & 11.95 & --- & --- & --- & Rejected \\
H05 & Decode-only MTP & H01 & 26.97 & 1032.44 & 11.27 & --- & --- & --- & Rejected \\
H06 & Per-batch notification set to 1 & H01 & 27.05 & 678.47 & 12.10 & --- & --- & --- & Neutral \\
H07 & Fused QK normalization and RoPE & H01 & 27.04 & 675.79 & 12.04 & --- & --- & --- & Neutral \\
H08 & DeepGEMM MoE backend & H01 & 26.46 & 1155.84 & 24.38 & --- & --- & --- & Rejected \\
H09 & 16K chunks and larger decode pools & H01 & --- & --- & --- & 29.86 & 13338.67 & 12.88 & Advanced \\
H10 & Retune large-token-count Triton MoE & H09 & 27.04 & 985.62 & 11.92 & 31.43 & 11289.50 & 13.07 & Advanced \\
H11 & MTP on prefill and decode & H10 & --- & --- & --- & 28.65 & 13908.74 & 10.94 & Rejected \\
H12 & Decode MTP, verification width 4 & H10 & --- & --- & --- & 28.29 & 13614.39 & 13.02 & Rejected \\
H13 & Restore 8K prefill chunks & H10 & 27.03 & 637.16 & 12.13 & 30.44 & 12334.03 & 13.65 & Adopted \\
H14 & Retune both MoE projections & H13 & 27.03 & 641.92 & 12.24 & 30.43 & 12403.83 & 13.47 & Neutral \\
H15 & Decode KV budget 1.2M, first trial & H13 & 27.04 & 636.20 & 12.23 & 30.44 & 12271.61 & 13.52 & Neutral \\
H16 & Queue-adaptive prefill, 2x tier & H13 & 27.03 & 663.29 & 12.14 & 31.49 & 11255.56 & 13.09 & Adopted \\
H17 & HPC-Ops MoE on decode & H16 & 27.03 & 660.63 & 11.93 & 31.51 & 11256.08 & 12.93 & Adopted \\
H18 & HPC-Ops MoE on prefill & H17 & 27.03 & 748.91 & 11.78 & 30.94 & 11979.96 & 12.53 & Rejected \\
H19 & Fuse prefill shared experts & H17 & 27.02 & 803.31 & 11.64 & 30.70 & 12271.21 & 12.44 & Rejected \\
H20 & Adaptive 4x tier and 32K budget & H17 & 27.04 & 662.16 & 11.98 & 32.39 & 10969.75 & 12.55 & Adopted \\
H21 & Decode MTP, verification width 2 & H20 & 27.02 & 676.14 & 12.58 & 29.39 & 13865.57 & 13.27 & Rejected \\
H22 & Triton dense FP8 prefill GEMM & H20 & 26.97 & 596.91 & 12.00 & 32.95 & 10203.88 & 13.32 & Adopted \\
H23 & Tune dense GEMM per shape & H22 & 27.03 & 605.31 & 11.97 & 32.92 & 10159.07 & 13.30 & Neutral \\
H24 & FA3 for decode & H22 & 26.99 & 909.96 & 13.68 & --- & --- & --- & Rejected \\
H25 & Decode KV budget 1.2M, retest & H22$^{a}$ & 27.04 & 836.29 & 11.80 & 32.99 & 10113.78 & 13.48 & Rejected \\
H26 & Two-choice prefill routing & H22$^{a}$ & 21.45 & 13044.75 & 7.11 & 18.64 & 34576.05 & 6.79 & Rejected \\
H27 & Proportional prefill chunks, 49K cap & H22$^{a}$ & 27.04 & 599.41 & 12.00 & OOM & --- & --- & OOM at 44 \\
H28 & Fuse RMSNorm and grouped quantization & H22$^{a}$ & 27.02 & 729.48 & 11.72 & 31.79 & 11616.29 & 11.68 & Default off \\
H29 & Additional dense GEMM shape tuning & H22$^{a}$ & 27.02 & 603.70 & 12.00 & 33.04 & 10230.64 & 13.70 & Neutral \\
H30 & Fused MoE summation epilogue & H22$^{a}$ & 27.00 & 781.37 & 11.74 & 31.52 & 11865.08 & 11.09 & Rejected \\
H31 & Decode pools: 512 slots, 2.0M KV & H22$^{a}$ & 27.03 & 602.19 & 11.95 & 32.94 & 10093.56 & 13.20 & Neutral \\
H32 & 32K prefill CUDA graphs & H22$^{a}$ & 27.04 & 609.52 & 12.00 & 30.50 & 11452.67 & 15.31 & Rejected \\
H33 & Retune prefill Conv1D launch & H22$^{a}$ & 27.04 & 592.16 & 12.00 & 33.14 & 9815.85 & 13.08 & Retained \\
H34 & Retune QK norm and fuse SiLU quantization & H33 & 27.04 & 568.34 & 12.14 & 33.55 & 9306.45 & 13.38 & Retained \\
H35 & Two-token QK norm tiling & H34 & 27.05 & 569.26 & 12.08 & 33.61 & 9409.86 & 13.45 & Adopted \\
H36 & Decode pools: 512 slots, 2.4M KV & H35 & 27.03 & 574.11 & 12.09 & 33.62 & 9534.36 & 14.46 & Neutral \\
H37 & cuBLASLt dense FP8 prefill GEMM & H35 & 27.04 & 518.90 & 12.23 & 34.34 & 8678.88 & 14.73 & Adopted \\
H38 & Write final Q/K/V in Conv1D & H37 & 26.52 & 3367.94 & 7.64 & --- & --- & --- & Default off \\
H39 & Selective GDN checkpoint writes
(activation unconfirmed) & H37
& 27.02 & 1575.29 & 12.40 & --- & --- & --- & Default off \\
H46 & Resize prefill pools, decode KV 1.6M & H37 & 27.05 & 516.67 & 12.35 & --- & --- & --- & Adopted \\
H47 & Expand decode KV to 2.0M & H46
& 27.05 & 523.76 & 12.20
& 34.41 & 8374.94 & 13.96 & Approved \\
\rowcolor{greyblue}
\multicolumn{10}{@{}l}{\textit{Startup checks without valid candidate measurements}}\\*
H55 & UCX transport settings & H01 & --- & --- & --- & --- & --- & --- & Failed \\
H56 & Prefill CUDA graph, first attempt (see H32) & H01 & --- & --- & --- & --- & --- & --- & Failed \\
H57 & TRT-LLM MoE backend, two attempts & H01 & --- & --- & --- & --- & --- & --- & Failed \\
H58 & CUTLASS MoE backend & H01 & --- & --- & --- & --- & --- & --- & Failed \\
H59 & CUTLASS dense FP8 backend & H01 & --- & --- & --- & --- & --- & --- & Failed \\
H60 & MTP on prefill and decode, early attempts (see H11) & H10 & --- & --- & --- & --- & --- & --- & Revised \\
\end{longtable}
\vspace{-0.8em}
\noindent $^{a}$H25--H33 used a restored H22 reference at 28 requests/s (27.04 QPS, 600.45 ms TTFT, 12.02 ms ITL). At 44 requests/s, H25--H32 used the restored reference (32.99 QPS, 9971.33 ms TTFT, 12.59 ms ITL), while H33 used the original H22 reference.

\vspace{2em}
\setlength{\tabcolsep}{3pt}
\begin{longtable}{@{\extracolsep{\fill}}>{\raggedright\arraybackslash}p{.308\linewidth}rrrr@{}}
\caption{H20 load sweeps, controls and confirmation runs. Repeated rows at the same offered rate follow execution order. All three H44 runs at 29.75 requests/s met the 670 ms mean-TTFT target, while all three H45 runs at 30 requests/s exceeded it. H46 was tested once at 29.75 requests/s. H47 was initially evaluated at 28 requests/s, with subsequent retests reported
in Table~\ref{tab:h20-cache-retests}.}
\label{tab:h20-load-sweeps}\\
\toprule
\textbf{Configuration or control} & \textbf{Offered req/s} & \textbf{Completed QPS} & \textbf{Mean TTFT (ms)} & \textbf{Mean ITL (ms)} \\
\midrule\endfirsthead
\multicolumn{5}{@{}l}{\textit{\tablename~\thetable\ continued}}\\
\toprule
\textbf{Configuration or control} & \textbf{Offered req/s} & \textbf{Completed QPS} & \textbf{Mean TTFT (ms)} & \textbf{Mean ITL (ms)} \\
\midrule\endhead
\midrule\endfoot
\bottomrule\endlastfoot
\rowcolor{greyblue}
\multicolumn{5}{@{}l}{\textit{Initial service, tuning and restoration checks}}\\*
H01, repeat & 28 & 27.03 & 674.03 & 12.06 \\
H01, rate sweep & 30 & 28.80 & 973.58 & 12.31 \\
H04, initial service & 35 & 30.03 & 5081.65 & 12.44 \\
H04, static 16K chunks & 35 & 31.09 & 4020.14 & 11.94 \\
Instrumented profiling run & 32 & 25.27 & 9987.68 & 10.97 \\
H10, 16K retuned stack & 40 & 31.39 & 8156.40 & 12.65 \\
H10, retuned-stack repeat & 44 & 31.37 & 11268.43 & 13.05 \\
H13, first verification run & 28 & 27.03 & 963.48 & 12.08 \\
H13, repeated verification & 28 & 27.03 & 645.59 & 12.12 \\
H25, first 1.2M KV probe & 28 & 27.02 & 900.44 & 11.83 \\
H22, restored reference for H25--H33
& 28 & 27.04 & 600.45 & 12.02 \\
H22, restored reference for H25--H32
& 44 & 32.99 & 9971.33 & 12.59 \\
H22, original reference for H33
& 44 & 32.95 & 10203.88 & 13.32 \\
H28, fusion disabled again & 28 & 27.03 & 597.87 & 12.01 \\
Instrumented profiling run 1 & 44 & 32.93 & 10252.24 & 13.62 \\
Instrumented profiling run 3 & 44 & 26.84 & 20777.37 & 11.47 \\
Restored stack, analysis run & 44 & 33.02 & 10080.05 & 13.37 \\
H35, restart check & 28 & 27.04 & 869.00 & 11.92 \\
H35, restart check & 44 & 33.63 & 9337.98 & 13.31 \\
H35, warmed repeat & 28 & 27.01 & 571.40 & 12.12 \\
\rowcolor{greyblue}
\multicolumn{5}{@{}l}{\textit{cuBLASLt saturation repeats, controls and latency boundary}}\\*
H38, flag disabled & 28 & --- & 523.63 & --- \\
H39, flag disabled & 28 & --- & 523.03 & --- \\
H40, saturation repeat 1 & 44 & 32.91 & $\sim$10685 & $\sim$14.2 \\
H40, saturation repeat 2 & 44 & 34.37 & $\sim$8639 & $\sim$15.2 \\
H40, later confirmations & 44 & 34.38, 34.40 & --- & --- \\
H41, restored control & 28 & 27.04 & 520.31 & 12.21 \\
H41, matched prewarm & 28 & 27.055 & 516.53 & 12.23 \\
H41, matched prewarm & 44 & 34.3115 & 8572.41 & 14.7034 \\
H42 & 29 & 27.97 & 595.03 & 12.38 \\
H43 & 29.5 & 28.42 & 636.18 & 12.52 \\
H44, run 1 & 29.75 & 28.64 & 659.06 & 12.65 \\
H44, run 2 & 29.75 & 28.65 & 658.23 & 12.62 \\
H44, run 3 & 29.75 & 28.66 & 658.03 & 12.61 \\
H45, run 1 & 30 & 28.83 & 699.00 & 12.68 \\
H45, run 2 & 30 & 28.88 & 678.72 & 12.67 \\
H45, run 3 & 30 & 28.87 & 676.13 & 12.71 \\
H46, resized pools (1.6M KV) & 29.75 & 28.65 & 655.27 & 12.60 \\
\end{longtable}

\begin{longtable}{@{\extracolsep{\fill}}lllrrrr@{}}
\caption{H20 task accuracy (\%) by configuration.
The reference column identifies the quality baseline for each trial. AIME 2024 included 30 problems. H54 reports the four-task evaluation before cache expansion. Appendix~\ref{workloads and evaluation protocols} reports the separate three-task evaluation after cache expansion.}
\label{tab:h20-all-support}\\
\toprule
\textbf{ID} & \textbf{Configuration} & \textbf{Quality ref.} & \textbf{GSM8K strict} & \textbf{AIME 2024} & \textbf{GPQA main} & \textbf{MMLU} \\
\midrule\endfirsthead
\multicolumn{7}{@{}l}{\textit{\tablename~\thetable\ continued}}\\
\toprule
\textbf{ID} & \textbf{Configuration} & \textbf{Quality ref.} & \textbf{GSM8K strict} & \textbf{AIME 2024} & \textbf{GPQA main} & \textbf{MMLU} \\
\midrule\endhead
\midrule\endfoot
\bottomrule\endlastfoot
H01 & Initial service & --- & 86.88 & 13.33 & 51.56 & 80.59 \\
H48 & 8K chunks, retuned MoE & H01 & 86.73 & 10.00 & 53.57 & 80.51 \\
H49 & Retune both MoE projections & H48 & 86.73 & 10.00 & 50.22 & 80.46 \\
H50 & Twofold adaptive chunks & H49 & 87.11 & 10.00 & 53.57 & 80.30 \\
H51 & HPC-Ops decode MoE & H50 & 86.58 & 13.33 & 52.68 & 80.58 \\
H52 & Triton dense prefill GEMM & H51 & 86.88 & 10.00 & 51.34 & 80.29 \\
H53 & QK retune and fused SiLU & H50 & 86.73 & 13.33 & 50.89 & 80.31 \\
H54 & cuBLASLt prefill GEMM & H53 & 86.58 & 10.00 & 52.68 & 80.59 \\
\end{longtable}
\endgroup